\documentclass[letterpaper]{article}

\usepackage[T1]{fontenc}

\usepackage{geometry}
\usepackage{setspace}

\usepackage{achemso}

\usepackage{graphicx}
\usepackage{float}
\newfloat{scheme}{htbp}{los}
\floatname{scheme}{Scheme}
\floatname{chart}{Chart}
\newfloat{graph}{htbp}{loh}

\usepackage{chemformula} 
\usepackage[version = 4]{mhchem} 

\usepackage{textgreek}
\usepackage[normalem]{ulem}
\usepackage{authblk}
\author[1,2]{Wibke Bronsch*}
\author[1]{Kristof Zielke}
\author[1]{Malte Wansleben}
\author[1]{Sebastian Baum}
\author[3]{Ebrahim Ghanbari}
\author[3]{Thorsten Wagner}
\author[1]{Cornelius Gahl}
\author[1]{Martin Weinelt*}
\affil[1]{Freie Universit\"at Berlin, Fachbereich Physik and Halle-Berlin-Regensburg Cluster of Excellence CCE, Arnimallee 14, 14195 Berlin, Germany}
\affil[2]{Elettra - Sincrotrone Trieste S.C.p.A., Strada Statale 14 - km 163.5 in AREA Science Park, 34149 Basovizza, Trieste, Italy}
\affil[3]{Johannes Kepler University Linz, Institute of Experimental Physics, Altenberger Str. 69, 4040 Linz, Austria}

\title{Unveiling the ultrafast multicomponent decay dynamics of Frenkel excitons at an organic semiconductor/metal interface}

\date{*Email: wibke.bronsch@elettra.eu, weinelt@physik.fu-berlin.de}

\begin{document}

\maketitle

\begin{abstract}
Understanding how excitons relax at organic–metal interfaces is key to designing efficient hybrid semiconductor devices. 
Here we combine differential reflectance and time-resolved two-photon photoemission of \textalpha‑sexithiophene films on Au(111) and model the exciton dynamics within a rate-equation framework that includes interfacial charge and energy transfer, long-range Förster migration, and exciton–exciton annihilation. 
By fitting interface- and bulk-related processes, we disentangle the competing decay channels and pinpoint the time windows where each process dominates. 
An important ingredient for transport and efficient exciton-exciton annihilation is delocalization, with a Förster radius spanning several molecules.
Mapping exciton lifetimes as a function of distance from the electrode reveals how proximity to the metal converts long-lived excitations into rapidly quenched states. 
This yields a distance-resolved picture of exciton relaxation that can guide the engineering of hybrid interfaces for optoelectronic applications.
\end{abstract}





\section{Introduction}
Excitons are the fundamental electronic quasiparticle excitations in organic semiconductors.\cite{Dimitriev2022,bardeen2014,bredas2014}. Their formation and decay are crucial in optoelectronic applications, governing charge separation and carrier recombination and thus device performance.\cite{koch2007}
Organic materials predominantly host strongly localized Frenkel-type excitons. Due to weak screening of the electron–hole interaction at the molecular site, this results in a significant difference between the transport and optical gap of about 1\,eV. The radiative recombination time of Frenkel excitons is typically on the order of 1\,ns. \cite{scholz2004,marks1998,thompson2022}
Within this time, excitons migrate through an organic semiconductor by F\"orster transfer. 
In heterostructures, this migration will allow excitons to travel toward an interface, where additional decay channels like energy or charge transfer can reduce the exciton lifetime by several orders of magnitude. \cite{theilen2025,varene2012-2,dutton2005} Furthermore, at high excitation densities, interaction between excitons becomes significant. 
Exciton-exciton annihilation (EEA) is known to limit fluorencence from chromophores in condensed matter.\cite{foerster1948}\\
Time-resolved photoemission spectroscopy is a very powerful technique for investigating the energetics and population dynamics of excitons, particularly in well-ordered thin organic films.\cite{dutton2005,steidel2024,monahan2016,bogner2016,bogner2015,zhu2015a,varene2012-2,chan2011}.
An ultrashort optical pump pulse lifts electrons from occupied into formerly unoccupied states, while a subsequent probe pulse ionizes and, thereby, probes the population of the excited state.
In the last decade time-resolved photoemission has been used to elucidate the exciton formation process itself \cite{varene2012-2, theilen2025} as well as the exciton decay via energy or charge transfer to a metal substrate. \cite{zhu2009,stallberg2019,stallberg2022}
In the material class of polyacenes the conversion of primary excited singlet excitons into meta-stable triplet excitons through so called singlet fission provoked attention as a promising pathway for photovoltaic applications. \cite{chan2011}
Recent advances in the field of orbital tomography even allowed for mapping the exciton wavefunction of Frenkel excitons \cite{theilen2025}. \\
Further promising case studies on interfaces between organic semiconductors and transition metal dichalcogenites explored charge transfer excitons and hybrid excitons at organic/inorganic interfaces opening new interesting routes for application and insights in fundamental processes.\cite{gierster2024, bennecke2025}\\
Most studies concentrate on exciton formation and decay on femtosecond-to–few-picosecond time scales and on ultra‑thin films (monolayer to few layers), leaving the analysis of exciton population dynamics largely qualitative. In this work we introduce a compact rate‑equation framework that explicitly includes exciton migration within the organic film, as well as interfacial charge/energy transfer and exciton–exciton annihilation as competing de-excitation channels. 
By moving beyond empirical single‑ or multi‑exponential fits, the model connects transient signals to physically meaningful parameters—distance‑dependent interfacial transfer rates, exciton diffusion coefficients, and annihilation constants—yielding a quantitative, spatially resolved picture of exciton relaxation at organic/metal interfaces.
\\
To this end, we investigate the dynamics of the exciton population in \textalpha-sexithiophene (\textalpha-6T) films on Au(111) as a model organic-semiconductor/metal interface.
$\alpha$-6T is a prototypical organic semiconductor, that forms well-ordered films on coinage metal surfaces \cite{kiel2007,wagner2015,bronsch2018_a}.
A recent study by Theilen {\it et al.} questioned the view that a Frenkel exciton in \textalpha-6T is strictly confined to a single  molecule,\cite{theilen2025}
opening the discussion of how exciton migration within the molecular film can mitigate the reduction of the effective exciton density by channeling excitons toward available sinks.
Here we focus on up to 10 monolayer thick films in which Förster-type exciton transfer becomes effective and where, in addition to the interface-mediated decay, we observe a faster decay channel that we attribute to exciton–exciton annihilation. To elucidate these processes, we combine optical reflectance spectroscopy and time-resolved two-photon photoemission (tr-2PPE).
Optical spectroscopy of thin films provides the absorption profile and the optical gap, which we use to choose photon energies for resonant excitation. 
Time-resolved 2PPE then gives direct evidence that resonant excitation can populate the bottom of the exciton band. \\
To disentangle the different ultrafast decay channels of the exciton population, we analyze the dynamics applying a rate equation model based on F\"orster theory. 
The simulation quantifies that on timescales of 10th of  picoseconds (ps), diffusive exciton migration in combination with nonradiative loss to the Au substrate is the dominant decay process, whereas on shorter timescales, exciton-exciton annihilation dominates. The F\"orster radius associated with the annihilation extends over several molecules.

\section{Results and discussion}
\subsection{Differential Reflectance Spectroscopy}
\begin{figure}[t]
\centering
\includegraphics{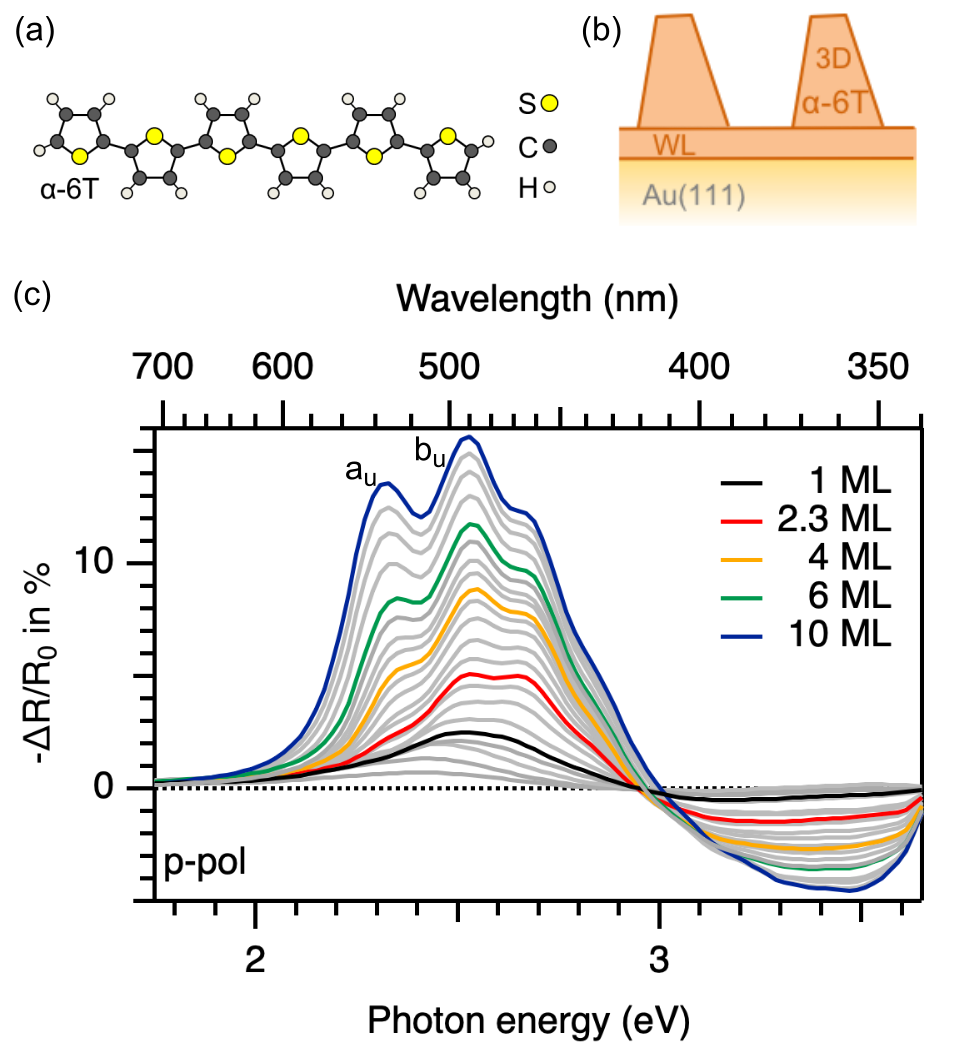}
\caption{{\bf (a)} Ball and stick model of the \textalpha-6T molecule in its planar configuration. {\bf (b)} Cartoon of the Stransky-Krastanov growth mode for \textalpha-6T, in which first two layers form a wetting layer (WL) and then 3D crystallites are formed on top of the WL. {\bf (c)} Coverage-dependent DR-spectra recorded for p-polarized light during growth of the \textalpha-6T film on Au(111).}
\label{fig:DRS}
\end{figure}

To determine the optical band gap of the \textalpha-6T film, we recorded differential reflectance (DR) spectra during film growth on Au(111) surfaces \cite{McIntyre1971,forker2009,moldt2015} 
using the experimental setup described in Ref.\citenum{navarro-quezada2015}.
In brief, the sample was illuminated by a Xe lamp at an angle of incidence of $65^{\circ}$ and the specularly reflected beam was split by a Glan-Thompson prism into its s- and p-polarized components recorded by two miniature spectrometers, respectively.
Thin organic films were prepared by depositing \textalpha-6T (ball and stick model in Fig.\,\ref{fig:DRS}a) from a Knudsen cell held at 533\,K onto a Au(111) surface at room temperature. 
Simultaneously to the optical spectroscopy, we performed photoelectron emission microscopy in order to monitor the film morphology during deposition,\cite{bronsch2018_a} which confirmed a Stranski-Krastanov growth mode typical for the growth of \textalpha-6T on noble metal surfaces (\textit{cf.} growth scheme in Fig.\,\ref{fig:DRS}b) \cite{sun2012,wagner2015}. 
Figure\,\ref{fig:DRS}c depicts p-polarized DR spectra of the S$_1$ absorption band as a function of \textalpha-6T coverage.
The blue curve in Fig.\,\ref{fig:DRS}c shows the DR spectrum of the completed film with a nominal coverage of 10\,ML. 
The lowest transition, the S$_1$ absorption band, ranges from about 2 to $> 3$\,eV.
The DR signal changes sign at $\sim 3.0$\,eV because absorption decreases and the angle of incidence of $65^{\circ}$ exceeds the Brewster angle of the dielectric layer/metal interface.
The maxima of the first and second peak within the S$_1$ absorption band are observed at 2.3 and 2.5\,eV, respectively. 
The photon energy of both transitions agrees well with the absorption lines of \textalpha-6T single crystals for polarization along the {\it ac} crystal plane.\cite{tavazzi2006}
The additional transitions, which appear in the high energetic shoulder of the 2.5\,eV peak, can be described by a vibrational progression with a level spacing of $\sim 180$\,meV. 
This spacing matches the energy of the ring breathing mode of thiophene-derived molecules.\cite{spano2006a,spano2010,sun2012} 
The coverage dependence of the DR signal reveals that the spectrum consists of contributions of Davydov-split components coupling to vibrations in accord with the four molecules per unit cell of the \textalpha-6T bulk crystal structure. 
The Davydov component at 2.3\,eV is observed only for coverages higher than one monolayer indicating a transition in the adsorption geometry. \cite{bronsch2018_a}
Scanning tunneling microscopy studies by Kiel {\it et al.} show that the molecules in the first monolayer  lie flat on the surface and build a superstructure with one molecule per unit cell \cite{kiel2007}.
It was recently proven that the \textalpha-6T molecules in the second layer also adsorb with their long axis parallel to the substrate but slightly tilted, indicating enhanced intermolecular coupling as film thickness increases \cite{scarbath-evers2020}.
For the crystallites on top of the wetting layer, we therefore can assume a similar structure as for bulk \textalpha-6T single crystals with 4 molecules per unit cell arranged in a herringbone pattern \cite{muccini1998} with the long molecular axis predominantly parallel to the surface.
We thus assign the first two peaks of the DR spectra to the a$_{\rm u}$ and b$_{\rm u}$ Davydov components, respectively \cite{sun2012}.
The corresponding a$_{\rm g}$ and b$_{\rm g}$ components cannot be accessed by dipole-allowed optical transitions.
In reverse, the a$_{\rm u}$ and b$_{\rm u}$ Davydov components suggest that the islands on top of the wetting layer crystallize in a structure similar to \textalpha-6T bulk with four molecules per unit cell. 
The blurring of the vibrational fine-structure for sub-monolayer to monolayer coverage is readily explained by the strong coupling of the \textalpha-6T molecules to the Au(111) substrate, which leads to ultrafast quenching of the optical excitation.

In a previous study of \textalpha-6T on Au(111), Varene {\it et al.} showed that formation of the S$_1$ Frenkel exciton is possible when exciting with 3.0\,eV photon energy \cite{varene2012-2}. 
In their measurements, they observed a relaxation shift of the excitonic peak by 0.9\,eV within 100\,fs and concluded that exciton formation requires an interband transition from the highest occupied molecular orbital (HOMO) to the lowest unoccupied molecular orbital (LUMO) and subsequently formation of a bound electron-hole pair. 
According to the DR data in Fig.\,\ref{fig:DRS}c, the photon energy of $3.0$\,eV corresponds to the high-energy tail of the S$_1$ transition and is therefore close to the width of the transport gap.
In contrast, we performed experiments tuning the pump photon energy in resonance with the two Davydov split sub-levels of the S$_1$ absorption band, well below the interband transition energy. 

\begin{figure}[t]
\includegraphics[width=0.62\textwidth]{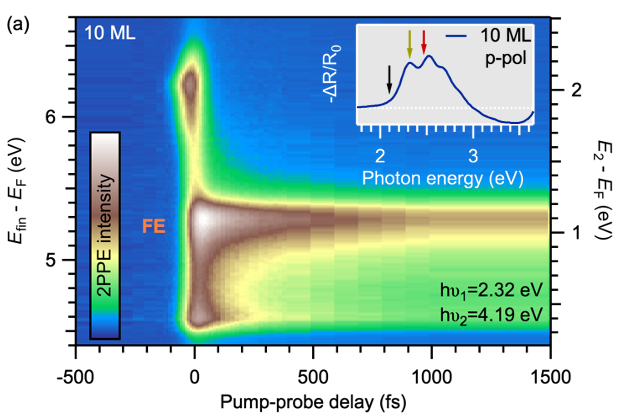}
\includegraphics[width=0.39\textwidth]{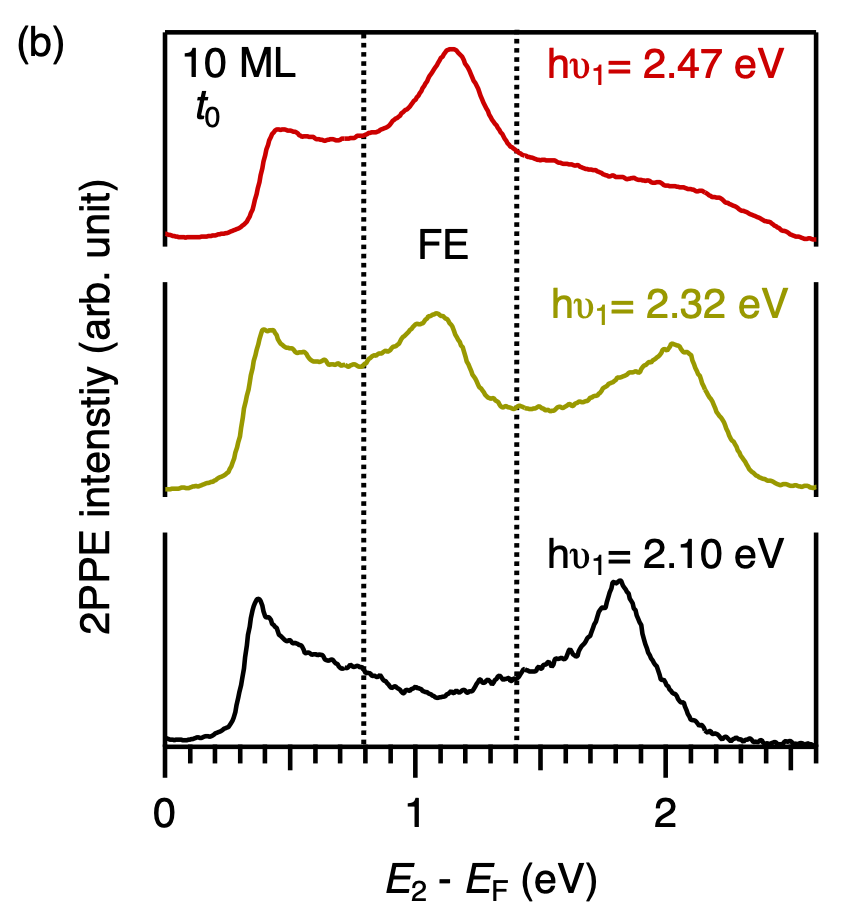}
\caption{{\bf (a)} 2PPE intensity map recorded for a \textalpha-6T film with a nominal coverage of 10\,ML with photon energies of h$\nu_1=2.32$\,eV and h$\nu_2=4.19$\,eV. The 2PPE intensity is shown as a function of final state and intermediate state energy (left and right axis, respectively) and pump-probe delay (bottom axis). The inset shows the DR signal observed for the same coverage. The small arrows mark the photon energies of 2.10\,eV (black), 2.32\,eV (olive) and 2.47\,eV (red) corresponding to the pump-photon energies used in the 2PPE experiments shown in panel (b). {\bf (b)} 2PPE intensity at zero pump-probe delay as a function of intermediate state energy observed for pump photon energies of 2.10\,eV (black curve), 2.32\,eV (olive curve) and 2.47\,eV (red curve).}
\label{fig:2PPE1}
\end{figure}

\begin{figure}[t]
\includegraphics[width=0.60\textwidth]{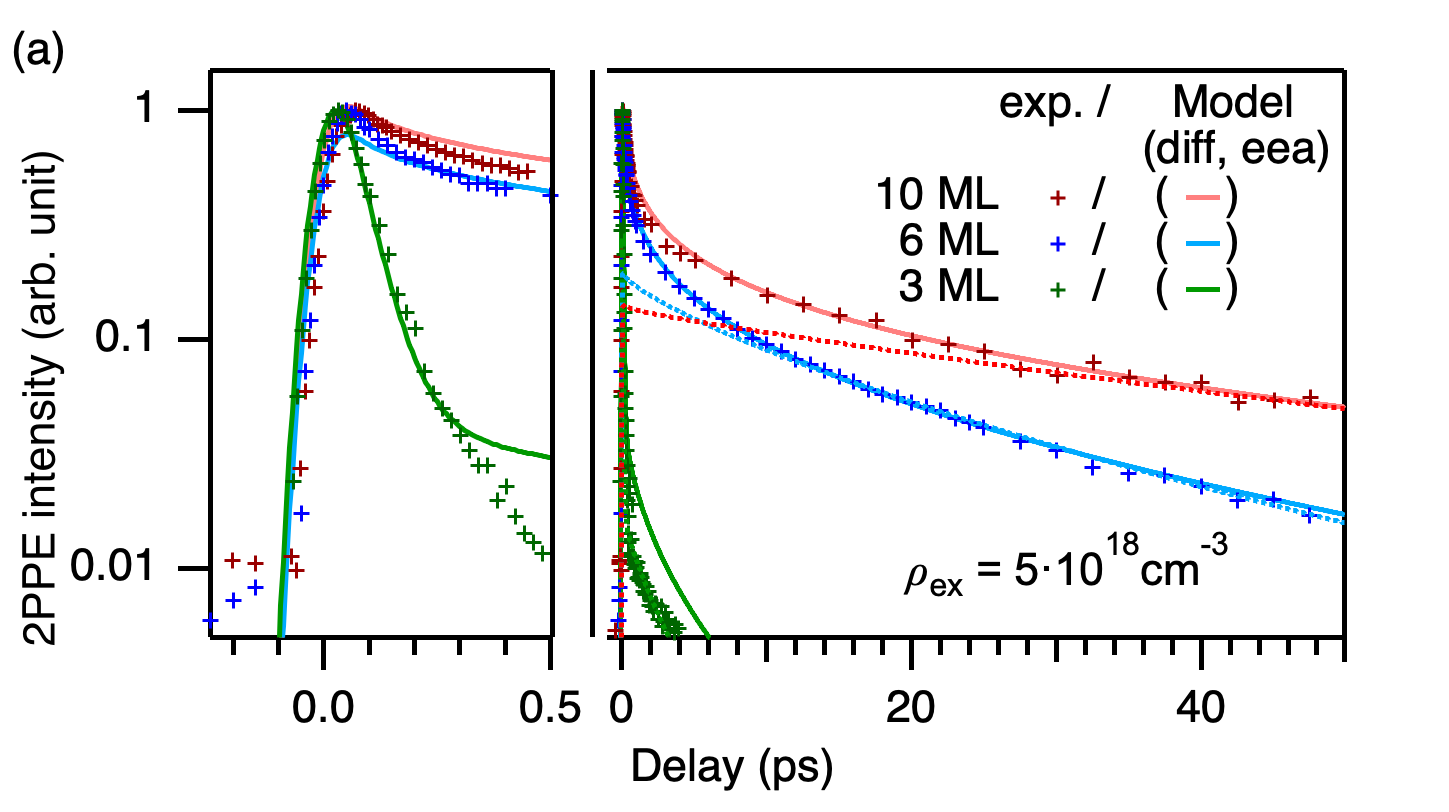}
\includegraphics[width=0.41\textwidth]{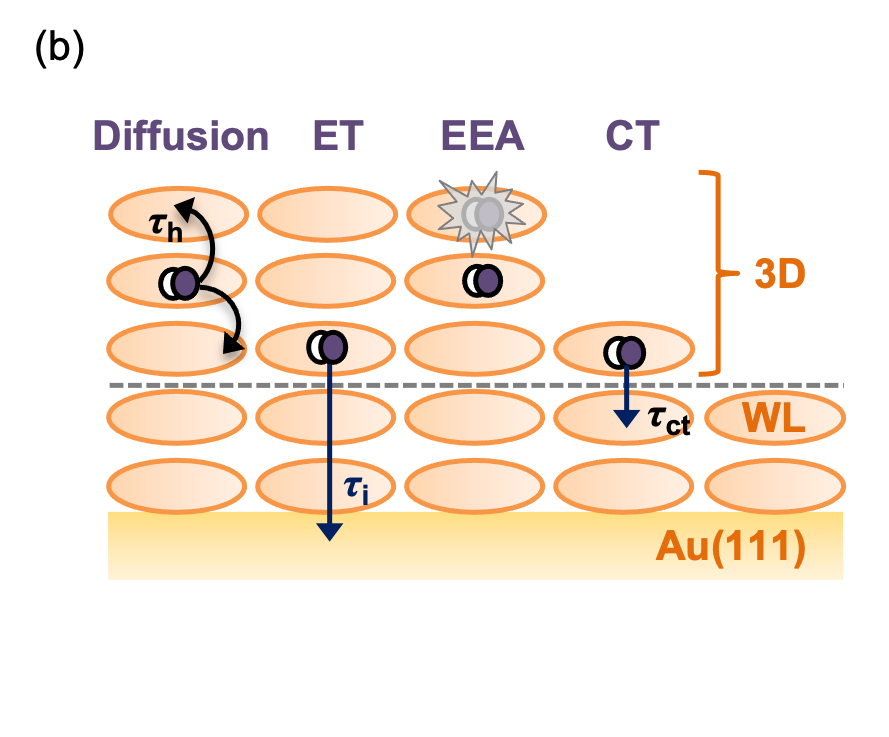}
\caption{{\bf (a)} Coverage dependent time-resolved traces of the  exciton peak intensity as a function of pump-probe delay for excitation with 2.47\,eV photon energy (markers). The multi-exponential decay of the 2PPE intensity is explained by the interplay of the different processes indicated in panel (b) of the figure. Solid lines show traces modeled according to Eq.\,\ref{equ:model}. The dotted curves display the result when EEA is not considered. {\bf (b)} Schematic illustration of the fundamental processes influencing the relaxation dynamics: diffusive exciton migration, distance dependent energy transfer (ET) into the substrate, exciton-exciton annihilation (EEA) and charge transfer (CT) at the interface of crystallites and wetting layer.}
\label{fig:2PPE2}
\end{figure}

\subsection{Time-resolved Two-Photon Photoemission Spectroscopy}
Building on our DRS results, we performed tr-2PPE measurements using a regenerative Ti:sapphire laser system at a repetition rate of 300\,kHz feeding two optical parametric amplifiers (OPAs). Thereby the pump and probe photon energies can be tuned independently.
In the following we will report data acquired for photon energies of 2.10, 2.32, and 2.47\,eV, respectively, for the pump and 4.19\,eV for the probe pulses. 
The kinetic energy of the emitted photoelectrons was measured with a hemispherical electron analyzer. 
Working with a pass energy of $E_{\rm pass}=25$\,eV in the low angular dispersion mode we are able to simultaneously detect photoelectrons with final state energies between 4.19 and 7.2\,eV above the Fermi level $E_F$. 
In order to reduce the mobility of the \textalpha-6T molecules and minimize beam damage the sample was cooled with liquid nitrogen to 120\,K during the measurements. 
For working at well defined coverages, we calibrated the \textalpha-6T coverage via temperature-programmed desorption spectroscopy (for details see Ref.~\citenum{bronsch2018_a}).
Figure\,\ref{fig:2PPE1}a shows an intensity map of the 2PPE signal as a function of final state energy (left axis) and pump-probe delay (bottom axis) for resonant excitation with 2.32\,eV photon energy.
A detailed description of the handling of the raw data is given in the Supporting Information (SI). 
At a final state energy of $(5.3\pm0.1)$\,eV (left ordinate), we observe a long-lived signal which originates from an \textalpha-6T-related intermediate state at $(1.1\pm0.1)$\,eV above $E_{\rm F}$ (right ordinate).
We assign this state to the Frenkel exciton. 
Please note that excitons are two-particle bound states, with lowered energy due to the attractive Coulomb interaction between electron and hole.  
When assigning there position in the one-particle electronic band structure probed by 2PPE, we need to consider the one-particle states related to the investigated transition.
The S$_1$ Frenkel exciton corresponds to a HOMO-to-LUMO excitation. 
When we are probing an electron from the S$_1$ exciton, we have to break the electron-hole bond, which leaves a state with a photohole in the HOMO. 
Therefore the energetic position of the state within the 2PPE spectrum will be lowered by the exciton binding energy with respect to the LUMO.
\cite{Weinelt2004,weinelt2005}
\\
The short-lived 2PPE intensity at final state energies above 5.8\,eV belongs to two-photon absorption of the HOMO and the n=1 image-potential state \cite{bronsch2018_a}. 
In the latter case, the role of pump and probe pulses is reversed, as seen by the decay toward negative delays.
\\
To make sure that the observed long-lived state is excited by an \textit{intra}-molecular transition, we repeated the experiment with an excitation energy of 2.1\,eV.
Since this energy is below the onset of the S$_1$ absorption band (\textit{cf.} inset in Fig.\,\ref{fig:2PPE1}a), an intermediate state at $E-E_F=1.1$\,eV could only be populated via charge transfer from the Au substrate.
As obvious from the black curve in Fig.\,\ref{fig:2PPE1}b, we do not observe a peak at this intermediate state energy, which corroborates the assignment of the long-lived state to the directly excited S$_1$ Frenkel exciton.
The comparison of the photoemission data obtained for excitation with 2.1 and 2.32\,eV clearly shows that the exciton can be directly populated via excitation at the exciton band-bottom, as it was also recently shown by Nojima \textit{ et al.} for the case of triphenylene/graphite \cite{nojima2024}.
Furthermore, the amplitude of the exciton peak in comparison to the peaks belonging to the wetting layer is much higher in the case of excitation with 2.47\,eV than with 2.32\,eV.
This is in agreement with the higher oscillator strength of the b$_u$ compared to the a$_u$ component \cite{tavazzi2006} and confirms our assignment.
\\
In the following, we analyze the decay dynamics of the exciton population during the first 50\,ps after excitation. 
To this end, we performed a series of tr-2PPE measurements for different \textalpha-6T coverages with a primary excitation with 2.47\,eV photons.
From the wetting layer, no exciton signal is present in 2PPE spectra ({\it cf.} Figs.\,S2 and S3, SI). 
At this coverage, the 2PPE signal is dominated by hot electrons from the gold substrate and decays exponentially with a time constant of 60\,fs in the energy range of the exciton peak at intermediate state energy 0.8 - 1.4 eV ({\it cf.} Fig.\,S4, SI). 
For coverages higher than 3\,ML \textalpha-6T crystallites form, which are sufficiently decoupled from the substrate to support exciton formation.
Figure\,\ref{fig:2PPE2}a shows the population dynamics of the exciton in a semi-logarithmic plot for 3, 6, and 10~ML coverage. 
The left part of the figure focuses on the dynamics within the first 500\,fs after excitation, whereas the right part shows the full pump-probe delay range up to 50\,ps.
The time-resolved traces were extracted from the tr-2PPE measurements by integrating the signal in the gray shaded energy region in Fig.\,\ref{fig:2PPE1}b. 
In order to isolate the exciton population from a hot electron background at short timescales, we performed a background correction described in Sec.\,I\,B of the SI.
The transients in Fig.\,\ref{fig:2PPE2}a confirm the instantaneous population of the exciton state within the laser-pulse duration.
\\
With increasing \textalpha-6T coverage the average lifetime of the exciton population increases and its decay can be qualitatively described by a multi-exponential curve.
The different time constants describing the exciton decay within the first few picoseconds have been previously attributed to the relaxation from the LUMO into the exciton state followed by a trapping of the exciton due to polaron formation \cite{varene2012-2}.
We attribute the complex temporal behaviour to multiple decay mechanisms and nonuniform layer thickness, rather than to a superposition of exciton species.
The three main mechanism we are considering are illustrated in Fig.\,\ref{fig:2PPE2}b: (ET and CT) a non radiative decay mediated by the substrate interface, (Diffusion) exciton diffusion along the surface normal and (EEA) diffusive and direct exciton-exciton annihilation.
The influence of these processes on the population dynamics was evaluated by simulating the expected tr-2PPE signal with a rate-equation model based on Förster theory.\cite{fennel2015,goesele1975,jang1995}
Section\,III\,A of the SI shows how we derived the form of the equation used here.
The 2D exciton density $N_i$ of the $i$-th layer, with $i>3$ changes according to
\begin{align}
\label{equ:model}
\dot{N}_i =& -(k_i+k_{\rm S}) N_i + k_{\rm D}(N_{i+1} + N_{i-1} - 2 N_i) \\
&-\frac{1}{2 d} k_{\rm Q}(t) \left(\frac{1}{3} N_i + \frac{1}{3} N_{i - 1} +  \frac{1}{3} N_{i + 1}\right) N_i
\nonumber
\end{align}
with decay constants
\begin{align*}
k_{i} &= \frac{\Gamma}{((i-0.5)\cdot d)^3}, \\
k_{\rm S} &= \frac{1}{\tau_{\rm rad}}, \\
k_{\rm D} &= \frac{D_{\rm eff}}{d^2},\;{\rm and} \\
k_{\rm Q}(t) &=  4\pi\cdot 1.411 \sqrt[4]{k_{\rm S} D_{\rm eff}^3 R_{\rm ee}^{6}} +  \frac{2\pi}{3} \sqrt{\frac{\pi k_{\rm S} R_{\rm ee}^6}{t}}. 
\end{align*}
Here, we consider population decay rate constants due to: distance-dependent energy transfer (ET) into the substrate ($k_i$), spontaneous radiative recombination ($k_{\rm S}$), excition diffusion ($k_{\rm D}$) and exciton-exciton annihilation ($k_{\rm Q}$).
The relevant quantities for these processes are: the ET transfer rate $\Gamma$, the interlayer distance $d$, the fluorescence lifetime $\tau_{\rm rad}$, the diffusion constant $D_{\rm eff}$ and the F\"orster radius associated with exciton fusion $R_{\rm ee}$.
\\
We set $N_1(t) = N_2(t) = 0$ for all times $t$, which fits our observation that we cannot probe the exciton in the wetting layer ($i = 1$ and 2). 
For molecules in the third layer, which is directly above the wetting layer, we introduced an additional charge transfer (CT) channel with rate constant $k_{\rm CT}$ to account for the very fast relaxation dynamics observed in experiment ({\it cf.} green data points in Fig.\,\ref{fig:2PPE2}a), which leads to:
\begin{align}
\label{equ:modelb}
\dot{N}_3=& -(k_3+k_{\rm CT}+k_{\rm S}) N_3 + k_{\rm D} (N_{4} - 2 N_3)\\
&-\frac{1}{2 d} k_{\rm Q}(t) \left(\frac{1}{3} N_3 + \frac{1}{3} N_4  \right) N_3.\nonumber
\end{align}
\\
Since all observed time scales are still short compared to the fluorescence lifetime in the order of $\tau_{\rm rad}=700$\,ps \cite{marks1998} the $k_{\rm S}$-term can be neglected.
The main decay channel for excitons in \textalpha-6T layers of $\sim$10ML is substrate mediated (CT or ET) and, at sufficiently high excitation density, EEA. 
Charge transfer requires wavefunction overlap and, therefore, will be relevant only in the wetting layer or molecules directly in contact with it. 
According to Stallberg {\it et al.} \cite{stallberg2019}, the ET rate from an organic semiconductor in front of a Au(111) surface scales with $r^{-3}$, $r$ being the exciton's distance to the metal. 
They calculated the ET rate constant for excitons in the organic semiconductor PTCDA on Au(111) to be in the range of 4 (\AA/r)$^3$ ps$^{-1}$. 
Hence, also this mechanism mainly contributes to the decay of excitons in the layers closest to the substrate.\\

Excitons are redistributed within the crystallites by a diffusive transport via F\"orster transfer \cite{foerster1948}. 
Exciton diffusion and exciton-exciton annihilation are expected to be the dominant processes reducing the exciton population in crystallite regions located further away from the substrate.\\

For the substrate mediated decay we assumed the interlayer distance $d\sim$\,3\,\AA\,\cite{scarbath-evers2020} and decay constant $\Gamma\,=\,4$\,\AA$^3/\rm{ps}$ \cite{stallberg2019}.
All excitons reaching the wetting layer decay instantaneously. 
We furthermore include that the probability to probe an exciton in 2PPE decreases exponentially $\propto\exp(-0.1/(n-i))$ with its distance to the vacuum interface due to the finite inelastic mean free path of photoelectrons. 
The calculated decay curves were convolved with the 80-fs cross-correlation of pump and probe pulses.
As we discussed in Ref.\,\citenum{bronsch2018_a}, at an average coverage of 10\,ML 60\,\% of the surface is covered by crystallites.
In order to reach an average coverage of 10\,ML, the heights of the crystallites will hence be distributed over a mean of 13 layers on top of the wetting layer.
In the case of an average coverage of 6\,ML, we assume the crystallites being reduced to 2/3rd, leading to a surface coverage of only 40\,\% and a mean of 10 layers on top of the wetting layer.
\\

For the simulation we assume a Poisson distribution of crystal heights centered around 12 and 15 layers for the two coverages, respectively (blue and red curves in Fig.\,\ref{fig:2PPE2}a). 
The dashed curves were obtained by modeling diffusion, together with substrate-mediated decay, as the only processes that redistribute exciton populations within the layers. 
The solid curves also include EEA, which explains the accelerated decay observed at early times.
To produce the solid curves, we use an intermolecular hopping time $\tau_{\rm h}$ of 1\,ps, leading to a diffusion constant of $D=\tau_{\rm h}^{-1}\cdot d^2=6\cdot10^{-4}\rm{cm}^{2}\rm{s}^{-1}$, which is typical for organic semiconductors \cite{mikhnenko2015}. Instead, for the dashed curves, that do not include EEA, we increased $D$ to $12\cdot10^{-4}\rm{cm}^{2}\rm{s}^{-1}$ in order to describe the long range dynamics.
The modeled curves indicate that the long range dynamics are dominated by the diffusion, whereas the short range dynamics are not reproduced considering diffusion only.
\\
For high excitation densities, EEA additionally contributes to a non-exponential decay of the exciton population \cite{fennel2015}.
Applying the rate equation model, our data are described fairly well for a F\"orster radius for exciton fusion of $R_{\rm ee}\approx15\,\rm{nm}$, when assuming an exciton density of $n_{\rm e}=5\cdot 10^{18}\,{\rm cm}^{-3}$ according to our experimental conditions (for evaluation of the exciton density see SI).  
Considering the dimensions of 6T molecules, this corresponds to a migration over the full length of 5 molecules. Exciton delocalization over 10 or more molecules has been reported before in aggregates of tetracene \cite{Lim2004} and pentacene \cite{Sharma2020} referring to the phenomenon of supertransport of excitons. 
We ascribe this enhanced exciton-fusion radius $R_{\rm ee}$ to the high crystallinity of the organic film, leading to considerable wave-function overlap between the molecules.
A recent study by Theilen \textit{et al.} \cite{theilen2025} discussed the extension of the exciton wave function in a herringbone-like arrangement of 6T molecules in a four monolayer thin film grown on an oxygen-passivated Cu(110) surface. 
The authors show that in order to describe their orbital tomography data it is required to spatially extent the exciton wave function over at least three molecules along their short molecular axis, which agrees with our observation that the exciton is not confined to a single molecule as in a pure Frenkel-exciton picture. 
Giving their thin films and short exciton lifetimes of about 400\,fs the authors are not discussing effects of exciton migration in their work.\\
Comparing the dotted and solid curves in Fig.\,\ref{fig:2PPE2}a it becomes obvious that the dynamics on the few-ps timescale can only be described by including EEA, whereas the decay on the timescale of 10th of ps is purely determined by diffusion toward the interface sink. A comparison of diffusive (first term of $k_{\rm Q}$) and direct (second term of $k_{\rm Q}$) EEA based on the modeled curves is included in the SI. For the determined parameters, the terms of direct and diffusion-assisted EEA are equal after about 390\,ps. Therefore, direct EEA  dominates in our study.
\\
In the case of a film with nominal thickness of 3\,ML, a large fraction of the exciton population decays with a time constant of 50\,fs, which we attribute to charge transfer from molecules residing in the third layer into the wetting layer.
Our model slightly overestimates the observed exciton lifetime, likely because for layer thicknesses near the wetting layer the bulk structure is not fully developed and excitons can decay into the substrate.
Accordingly, only minor contributions from small crystallites with heights up to 6 layers are needed to describe the data. The total contribution of crystallites to the simulation curve sums up to 1.5\,\% of the contributing molecules. This is compatible with the observation of a two-dimensional gas of molecules on top of the wetting layer observed in the transition range from pure wetting layer to crystallite formation \cite{wagner2011,wagner2015}. 

\section{Conclusions}
In summary, we show that in \textalpha‑6T thin films resonant excitation at the low‑energy edge of the optical absorption band is sufficient to populate the S$_1$ Frenkel exciton. 
It is therefore not necessary to overcome the transport gap of the organic semiconductor.
For average coverages up to 10\,ML, both the experimental data and their theoretical description indicate that photoluminescence is negligible. 
The slow picosecond dynamics are well described by diffusive exciton migration towards and recombination at the metal substrate, with diffusion constants in the typical range for organic semiconductors. 
Exciton–exciton annihilation (EEA) accounts for the rapid sub‑picosecond decay observed at excitation densities commonly used in nonlinear optical experiments. 
An important ingredient for efficient EEA is exciton delocalization, with a Förster radius that spans about six molecules.\\
Finally, direct energy transfer to the metal substrate does not appear to be a dominant decay channel in crystallites, since the wetting layer already provides the primary quenching region.\\
These findings on the ultrafast generation and picosecond decay of excitons in \textalpha‑6T films should be generally applicable to exciton dynamics at metal/organic interfaces.

\section*{Acknowledgements}
The authors acknowledge funding by the Deutsche Forschungsgemeinschaft (DFG, German Research Foundation) -
CRC 1772 mol2Dmat (project B04, project ID 555467911).

\providecommand{\latin}[1]{#1}
\makeatletter
\providecommand{\doi}
  {\begingroup\let\do\@makeother\dospecials
  \catcode`\{=1 \catcode`\}=2 \doi@aux}
\providecommand{\doi@aux}[1]{\endgroup\texttt{#1}}
\makeatother
\providecommand*\mcitethebibliography{\thebibliography}
\csname @ifundefined\endcsname{endmcitethebibliography}
  {\let\endmcitethebibliography\endthebibliography}{}

\end{document}


\maketitle
\tableofcontents
\newpage

\pagenumbering{arabic}
\renewcommand{\thefigure}{S\arabic{figure}} 
\renewcommand{\theequation}{S\arabic{equation}} 

\section{Two-Photon Photoemission Data}
\subsection{Data Handling of the Raw tr-2PPE Data}
\begin{figure*}[ht]		
	\includegraphics{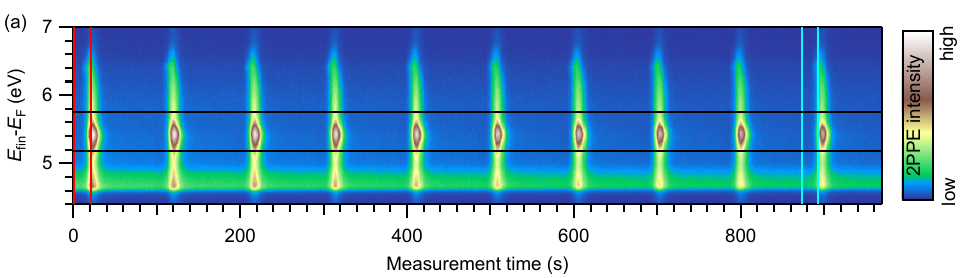}	
	\includegraphics{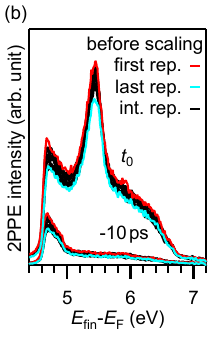}
	\includegraphics{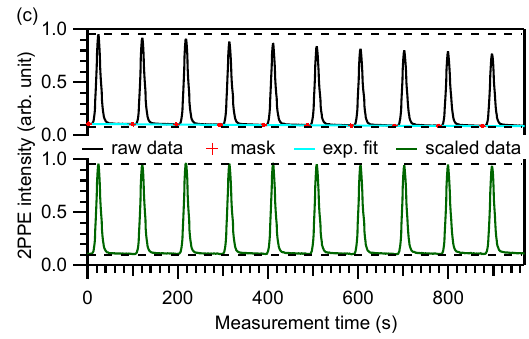}
	\includegraphics{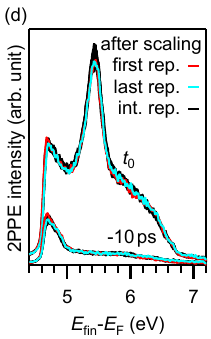}
	\includegraphics{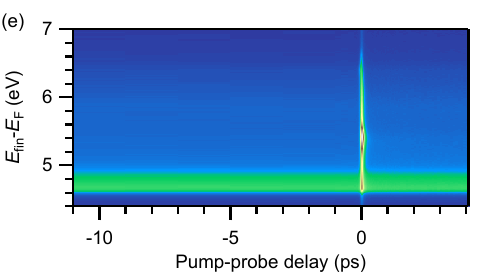}
	\includegraphics{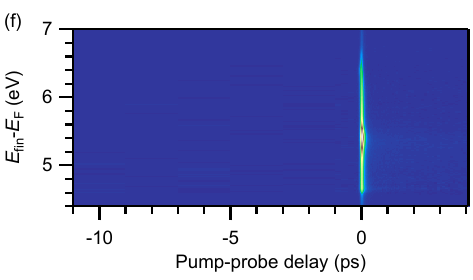}
	\caption{\footnotesize {\bf (a)} 2PPE intensity as a function of final state energy and measuring time for ten repetitions with non-equidistant pump-probe delays. {\bf (b)} 2PPE spectra for pump-probe delays of $t=0$ (larger amplitude) and $t=-12$\,ps (smaller amplitude) of each repetition. The first repetitions are marked in red, the last one in blue as shown in the map in (a). The spectra taken from the remaining repetitions are colored in black. {\bf (c)} 2PPE intensity summed in the energy range between the black horizontal lines drawn in (a) (black curve). The first five data points in each repetition (red markers) are used to fit the loss in intensity over time with an exponential function. To scale the data, they are multiplied with the inverse of the fit result (blue curve), so that each repetition is scaled to the first one (\textit{cf.} olive curve). {\bf (d)} Spectra shown in (b) after scaling. {\bf (e)} Summed 2PPE intensity of the scaled repetitions as a function of final state energy and pump-probe delay.
	{\bf (f)} Correlated 2PPE intensity. The non-correlated background signal (average of the first 5 spectra for large negative delays) is subtracted from the map shown in panel (e).}
	\label{fig:att_correction}
\end{figure*}

As reported in Ref.\citenum{Sander2014} by Sander {\it et al.}, $\alpha$-6T films of a monolayer thickness can show heat- and light-induced polymerization on noble metal surfaces like Ag(001) and Au(001).
In order to make sure that such effects do not distort our results on the exciton population dynamics, we carefully tracked changes in the 2PPE intensity as a function of the illumination time.
During the measurement time of $\sim 10^3$\,s for 10 delay scans, we observed a $\sim 20$\% decrease in 2PPE intensity.
To prevent deviations in the analysis of the lifetimes of the excited states due to this effect, an intensity-loss correction was applied to the raw data before performing further data evaluation. 
This correction accounts for 2PPE intensity losses due to small changes in the sample structure as well as decreases of the laser power.
The correction scheme is valid under the assumption that the relative signal loss is the same over the whole spectrum.
Figure\,\ref{fig:att_correction}a shows the raw data of 10 repetitions of a time-resolved measurement with non-equidistant pump-probe delay steps as a function of the measuring time.
To proof the reliability of the data, the angle-integrated, non-correlated background spectrum and the spectrum at temporal overlap were compared for each repetition, as shown in Fig.\,\ref{fig:att_correction}b. 
Afterwards, the intensity decrease was fitted as a function of the measurement time.
This is important especially for time-resolved measurements with non-equidistant pump-probe delays, since in this case the intensity loss with measuring time influences the fast contributions to the relaxation times stronger than the slower ones due to the higher density of data points for short pump-probe delays.
For this purpose, the series of angle-integrated spectra were plotted as a function of measuring time and integrated in the energy range of 5.18 to 5.75\,eV (\textit{cf.} Fig.\,\ref{fig:att_correction}c).
The integration window was chosen so that it is well above the low-energy cut-off and well below the image-potential state, since these two spectral features could show changes due to redistribution of the \textalpha-6T molecules on the surface (\textit{e.g.}, due to Oswald ripening), without implying changes in the chemical structure and hence in the electronic structure of the molecules.
To fit the intensity loss, the temporal evolution of the non-correlated background spectrum was fitted with a single exponential function (\textit{cf.} Fig.\,\ref{fig:att_correction}c).
The inverse of the resulting fit was then used as a scaling function. 
Figure\,\ref{fig:att_correction}d displays the spectra previously shown in part (b) after scaling.
Each row of the intensity map was multiplied with the scaling function before the individual repetitions were summed up and the averaged 2PPE intensity was plotted as a function of final state energy and pump-probe delay (\textit{cf.} Fig.\,\ref{fig:att_correction}e).\\
To distinguish the correlated 2PPE signal of the pump and probe pulses from the single-pulse background signal, the time-resolved measurements included a few data points at large negative delays (probe before pump pulse), where no two-color 2PPE signal is expected. 
The average of these spectra was used to determine the single-color 2PPE background and subtract it from each spectrum.
The background corrected version of the data shown in Fig.\,\ref{fig:att_correction}e is displayed in part (f) of the same figure.

\clearpage
\subsection{Extraction of Exciton Population Dynamics}

\begin{figure*}[h]
    \begin{minipage}[t]{0.49\textwidth}
    \centering
    \includegraphics[width=\textwidth]{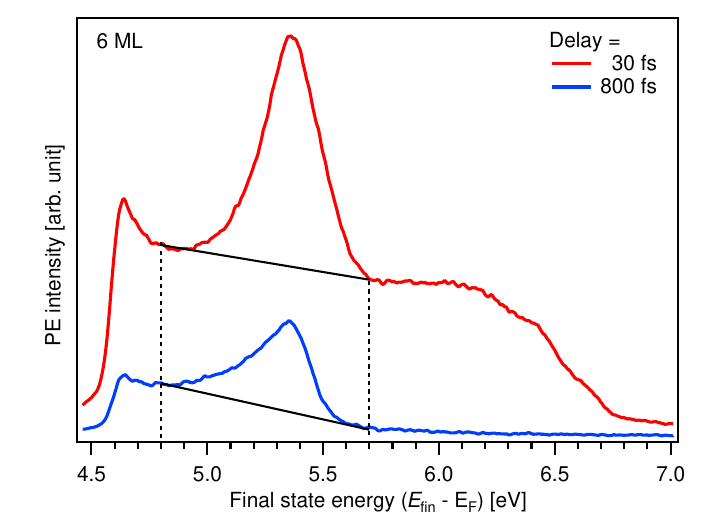}
	\caption{Linear background subtraction in the energy range of the exciton from 4.8 to 5.7\,eV, exemplarily shown for delays of 30\,fs and 800\,fs, respectively. The nominal $\alpha$-6T coverage was 6\,ML. At 30\,fs the background has additional contributions from short lived states, while at 800\,fs signal and background are solely from the exciton. This allows for background correction at early delays (see text and Fig.\,\ref{fig:lin_background}).}
	\label{fig:SOM_background}
	\end{minipage}
\hfill
\begin{minipage}[t]{0.46\textwidth}
    \centering
	\includegraphics[width=7.5cm]{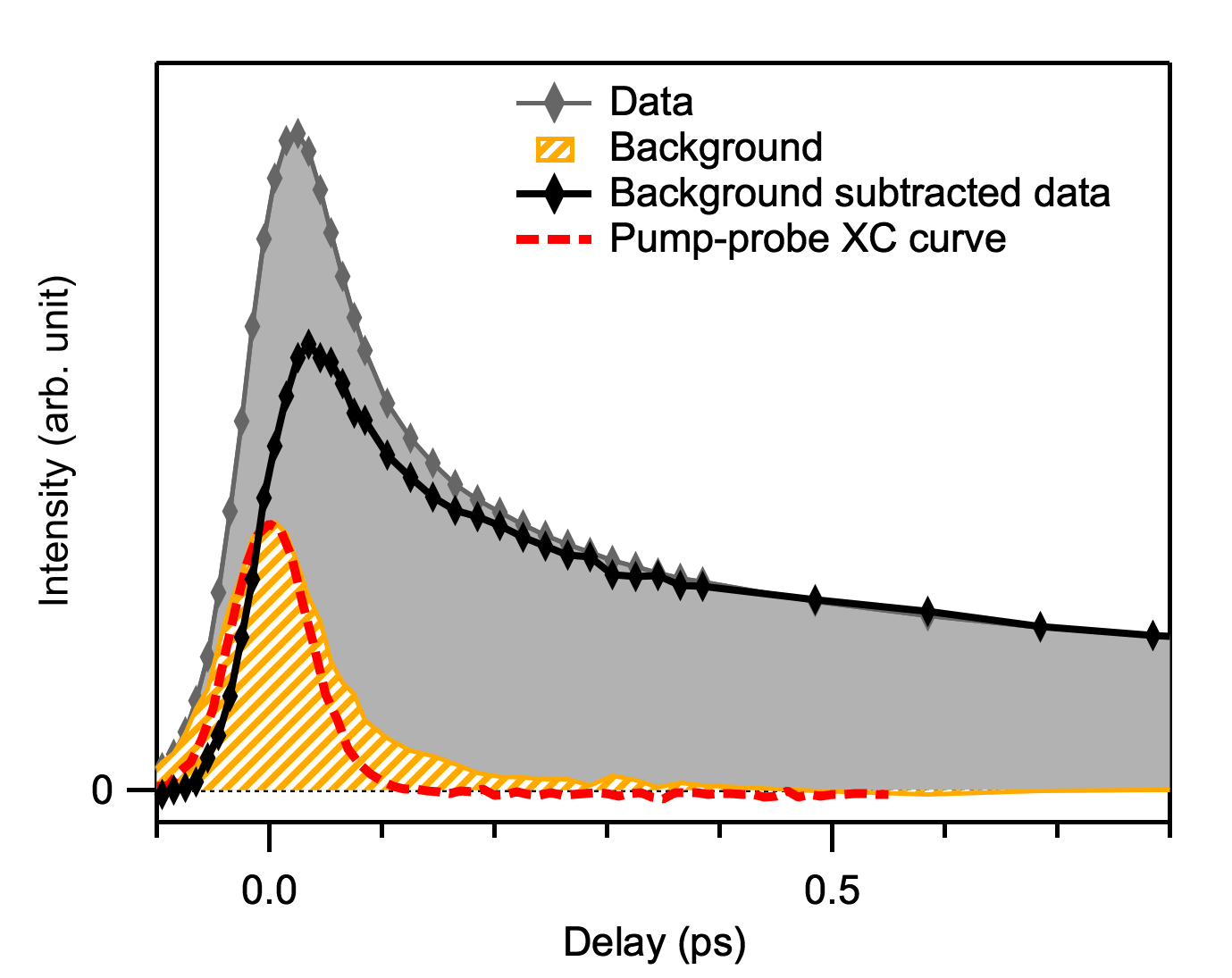}
	\caption{Comparison of raw data (gray) and background corrected data (black). The background determined from linear background subtraction of the energy distribution curves is shown in orange. The temporal evolution is close to the cross correlation curve of the pump- and probe pulses. A slight broadening is attributed to hot electrons excited by the pump pulse in the gold substrate.}
	\label{fig:lin_background}
	\end{minipage}
\end{figure*}

Around the temporal overlap of pump and probe pulses, the 2PPE signal contains contributions from the molecular excitons, but also from short-lived bulk states as well as from states excited with the UV- and probed with the visible pulses resulting in a background signal. Since the spectral shape of the background is difficult to determine, we isolate the exciton signal in an approximate way by the following procedure:\\
A linear background is subtracted in the energy range $E_{\mathrm{fin}}- E_{\mathrm{F}} = 4.8$ to 5.7\,eV  (see Fig.\,\ref{fig:SOM_background}) up to delays of 1\,ps, at which the signal only stems from the long-lived excitons (peak and background signals, respectively). At larger delays, the full signal amplitude in this energy range is attributed to the exciton. 
Under the assumption that the ratio of the scattering background to the signal originating from excitons remains independent of delay, a part of the linear background subtracted at short delays has to be considered as belonging to the exciton signal as well. Therefore the signal amplitudes with and without background subtraction are matched by scaling both to the full signal in the delay range of 0.8 to 1.0\,ps.
As a test, we made sure that the background signal extracted for short delays has a shape close to the pulse cross-correlation with a small asymmetry originating from hot electrons excited in the metal substrate. 
The peak signal approximates the background-free exciton signal. 
Figure\,\ref{fig:lin_background} shows the determined background (orange curve) in comparison to the cross correlation of the pump- and probe beam (dashed red curve) as well as the raw and background corrected data (gray and black curve) considering the intensity integrated over the range of 4.8 to 5.7\,eV. 

\clearpage
\subsection{Coverage Dependent tr-2PPE Data}
\begin{figure*}[h]
	\includegraphics{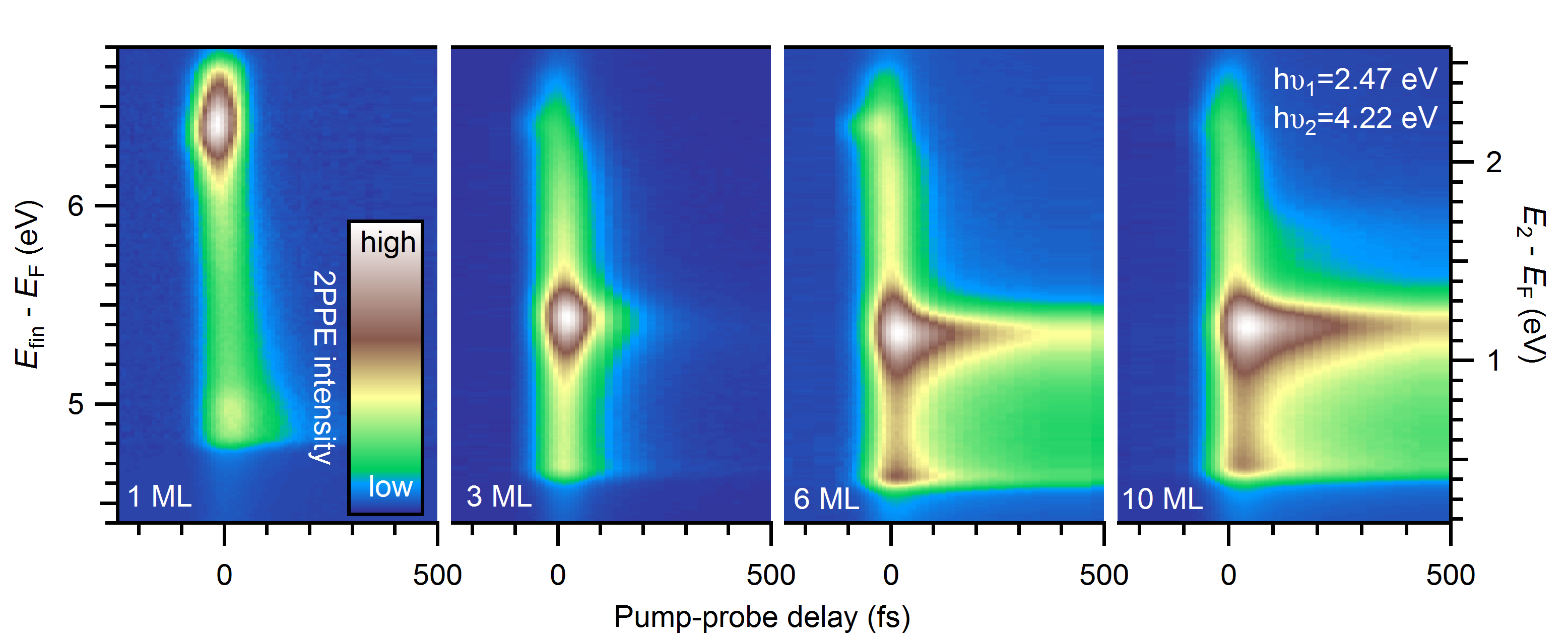}
	\caption{2PPE signal as a function of pump-probe delay and final state (left axis) or intermediate state (right axis) energy for different nominal coverages (1, 3, 6 and 10\,ML) of \textalpha-6T on Au(111). The data were recorded using the photon energies $h\nu_1=(2.47\pm0.02$)\,eV and $h\nu_2=(4.22\pm0.02$)\,eV.}
	\label{fig:SOM_maps}
\end{figure*}
\begin{figure*}[t]
\begin{minipage}[t]{0.4\textwidth}
    \centering
\includegraphics{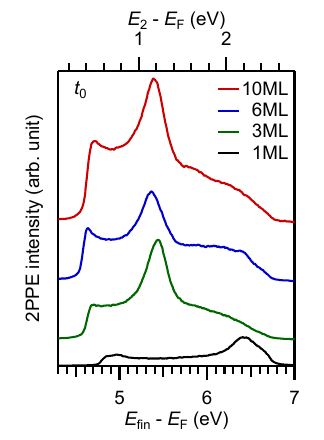}
	\caption{2PPE spectra at zero pump probe delay for different average coverages of \textalpha-6T on Au(111): 1\,ML (black), 3\,ML (green), 6\,ML (blue) and 10\,ML (red).}
	\label{fig:SOM_spectra}
	\end{minipage}
\hfill
\begin{minipage}[t]{0.5\textwidth}
    \centering
	\includegraphics{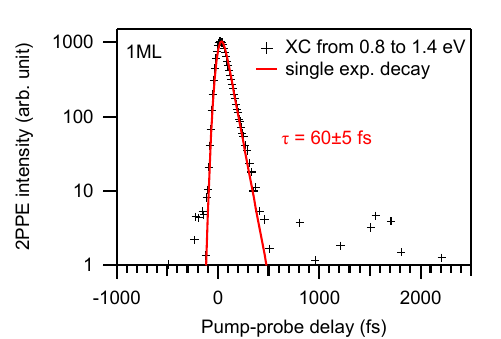}
	\caption{Cross-correlation intensity curve of a 1\,ML thick film of \textalpha-6T on Au(111) in the intermediate state energy range of 0.8 to 1.4\,eV, where the exciton is observed for higher coverages. The data are described by a single exponential decay towards positive pump-probe delay with $\tau=(60\pm5$)\,fs.}
	\label{fig:XC_1ML} 
	\end{minipage}
\end{figure*}

The time-resolved 2PPE intensity traces for nominal \textalpha-6T coverages of 3, 6 and 10\,ML, which are shown in Fig.\,3a of the main text are extracted from the datasets shown in Fig.\,\ref{fig:SOM_maps}. 
Additionally we include the measurement for a 1\,ML thick film (left-most false-color plot), which shows no signature of the exciton (no enhanced 2PPE intensity at an intermediate state energy of $E-E_{\rm F}=(1.2\pm0.2$) eV). 
As we discussed in Ref.\citenum{bronsch2018_a}, the population of the exciton state with a sufficient lifetime to be resolved in our 2PPE experiments is only observed in the crystallites and not in the wetting layer.
For comparison the spectra taken at zero pump-probe delay are shown in Fig.\,\ref{fig:SOM_spectra}. 
For better visibility the different curves are offset with respect to each other.
\\
In Fig.\,\ref{fig:XC_1ML}, we show a cross-correlation curve taken from the data observed for the 1\,ML thick film in the intermediate state energy range of 0.8 to 1.4\,eV. 
We observe a mono-exponential decay with $\tau=(60\pm5$)\,fs, which we attribute to the relaxation of hot Au-substrate electrons.\cite{Bauer2015}
This hot electron background will also contribute to the 2PPE signal observed at higher \textalpha-6T coverage.
Although the timescale of the hot‑electron dynamics is of the same order of magnitude as the charge‑transfer process (which we assume occurs between the third layer and the wetting layer), Fig.\,\ref{fig:SOM_spectra} clearly shows that the exciton peak intensity in the 3‑ML film—superimposed on the hot‑electron background—constitutes at least 60\,\% of the total signal at that energy. 
Hence the pronounced short component of the relaxation cannot be explained solely by hot‑electron dynamics. 
An additional transfer channel at the interface between the crystallites and the wetting layer must be present.
\clearpage
\section{Exciton Density in 10ML $\alpha$-6T under Excitation Conditions of 2PPE Experiments}
\label{sec:ExDens}

\begin{figure}[h]
    \centering
	\includegraphics[width=10cm]{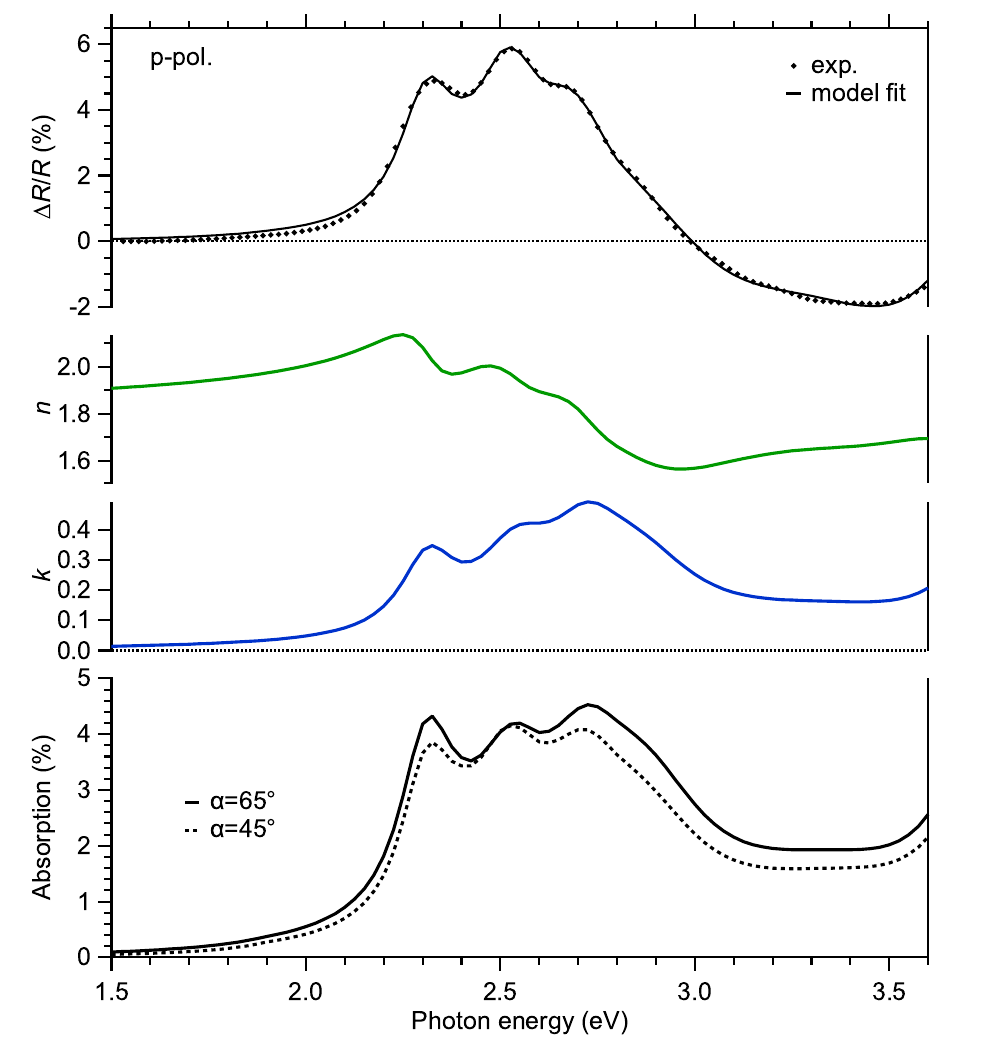}	
	\caption{DRS of 10\,ML $\alpha$-6T/Au(111): data points measured at an angle of incidence $\alpha=65^{\circ}$ in comparison to a fit of  dielectric continuum model to the p-pol. DRS data. The model delivers the real (green) and imaginary (blue) part of the refractive index which can be used to calculate the absorption in the molecular layer for different angles of incidence.}
	\label{fig:SOM_UVvis}
\end{figure}

The exciton density generated under the excitation conditions used in the 2PPE experiments can be estimated from our UV-VIS measurements. 
The upper part of Fig.\,\ref{fig:SOM_UVvis} shows the differential reflectance spectrum of 10\,ML $\alpha$-6T/Au(111) together with a simulation of DRS from a 3.0\,nm thick dielectric layer on a gold substrate according to Ref.\citenum{wakamatsu2006}. 
The dielectric function of the molecular layer is assumed to be isotropic and is constructed from a series of 6 Lorentzian lines while for the substrate the refractive index is taken from  Palik {\it et al.} \cite{Palik1991}. 
Energetic position, full width at half maximum (FWHM) and amplitude of the absorption lines are fitted to reproduce the DR spectrum for p-polarized light. Results are listed in Tab.\,\ref{tab:DRSfit}. 
\begin{table}[b]
    \centering
    \begin{tabular}{l|cccccc}
         & \,\, L1  & L2 & L3 & L4 & L5  & L6\\
        \hline
        Energy (eV) & \,\,2.310  & 2.525 & 2.713 & 2.855 & 3.365  & 3.700\\
        FWHM (eV) & \,\,0.163  & 0.240 & 0.237 & 0.364 & 0.750 & 0.242\\
        Amplitude & \,\,0.396 & 0.587 & 0.586 & 0.680 & 0.847 & 0.603 \\
        \hline
    \end{tabular}
    \caption{Parameters of Lorentzian absorption lines to fit the DRS spectrum. A layer thickness of $d=3$\,\AA\,and a background dielectric constant $\varepsilon = 3$ representing absorption lines at higher energies are assumed. Angle of incidence for DRS are $65^{\circ}$.}
    \label{tab:DRSfit}
\end{table}
\newline
\newline
Real  and imaginary  part of the refractive index, $n$ and $k$, are plotted in the two middle panels of Fig.\,\ref{fig:SOM_UVvis}. 
While the DR spectra were taken for an angle of incidence of 65$^{\circ}$, the angle of incidence in the 2PPE experiments was 45$^{\circ}$. 
Therefore, calculations have been repeated for the latter geometry. 
The absorption $A$  within the molecular layer is calculated from

\begin{eqnarray}
 R(\lambda) +T(\lambda) + A(\lambda) &=& R_0(\lambda)+T_0(\lambda) + A_0(\lambda) = 1\\
 A(\lambda)&=& R_0(\lambda)-R(\lambda) \; + \;  T_0(\lambda) - T(\lambda) + A_0(\lambda)
\end{eqnarray}
$R$ and $T$ denote the reflection and transmission, respectively, while $R_0$ and $T_0$ represent the corresponding quantities for real refractive index (without any absorption lines) in the adsorbate layer. 
Accordingly, we set $A_0=0$.
We find that the absorption in the energy range of the photon energies used in the 2PPE experiments amounts to about 4\,\% for a coverage of 10\,ML (lower part of Fig.\,\ref{fig:SOM_UVvis}), equivalent to an absorption per monolayer of $A_{\rm{ML}}=0.4$\,\%. 
\\\\
For the 2PPE experiments, the photon density per pulse and per cm$^2$ can be calculated by
\begin{equation}
n_{\rm{ph}}= \frac{P}{F\: h\nu\: A} = \frac{2.7\cdot 10^{-3} \rm{J/s}}{3\cdot 10^5 \cdot 2.47\cdot 1.6\cdot 10^{-19} \cdot 48500 \cdot 10^{-8} \rm{J/s \: cm}^2  } \approx 4.7\cdot 10^{13} \rm{cm}^{-2}
\end{equation}
\newline
with the power $P = (2.7\pm 0.2)$\,mW, 
repetition rate $F= 300$\,kHz, 
photon energy $h\nu =  (2.47\pm0.01)$\,eV, and the pump laser spot size on the sample 
$A = \pi (100\pm5)(109\pm5) \sqrt{2}\,\rm{\mu m}^2 = (4.85\pm0.33)\cdot10^4\,\rm{\mu m}^2$.
\\\\
An absorption of 0.4\% per monolayer results in an exciton density of $N_{\rm e} = n_{\rm e}^{\rm 2D}=1.9\cdot 10^{11}\,\rm{cm}^{-2}=0.0019\,\rm{nm}^{-2}$. 
This number has to be compared to the molecular density.
Analyzing thermal desorption spectroscopy and quartz-microbalance data in Ref.\citenum{bronsch2018_a}, we concluded that the molecular surface density of \textalpha-6T on Au(111) is $0.56\,\rm{nm}^{-2}$. 
Hence, we are exciting excitons in $\approx$0.6\,\% of the molecules in each layer of our molecular film.
\\\\
In order to deduce the 3D exciton density used in the simulation, we divide the 2D density per layer, as deduced above, by the thickness of a single layer of $d=3\,$\AA (Ref.\citenum{scarbath-evers2020}) and get
\begin{equation*}
n_{\rm e}=\frac{N_{\rm e}}{d}=\frac{1.9\cdot 10^{11}\rm{cm}^{-2}}{3\cdot10^{-8} {\rm cm}} \approx 6\cdot 10^{18}\,\rm{cm}^{-3}.
\end{equation*}
\clearpage
\section{Rate Equation Model}
\subsection{Influence of Direct and Diffusive Exciton-Exciton Annihilation}
\begin{figure*}[h]
    \centering
    \includegraphics{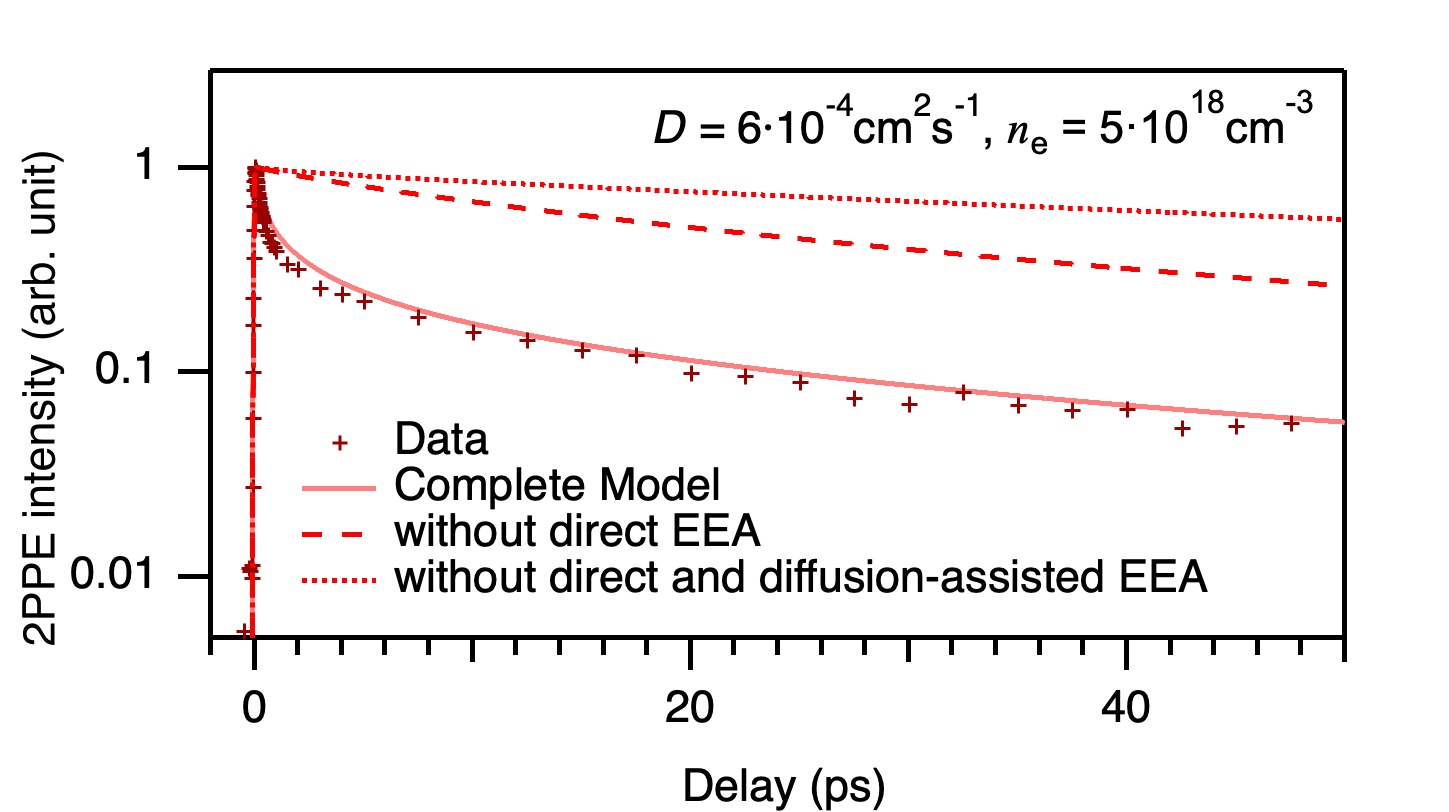}
	\caption{Comparison of experimental data and modelled exciton dynamics taking into account only exciton migration and decay at the interface (dotted curve), additional diffusive EEA (dashed curve) and direct EEA (solid curve).}
	\label{fig:SOM_C} 
\end{figure*}

In the main text we introduced exciton migration and femtosecond decay at the interface to the wetting layer, as well as direct and diffusive exciton-exciton annihilation (EEA) as main processes that determine the population dynamics on ps timescales. 
Figure\,\ref{fig:SOM_C} shows the improvements for describing the dynamics within the first 50\,ps from a model considering only migration (purely diffusion based model; dotted curve) when considering diffusion assisted EEA (dashed curve) and the complete model including also direct EEA (solid curve).
The direct EEA is the dominating factor for the dynamics in the first few ps due to its explicit time dependence.
Diffusive EEA due to exciton migration within the crystallites leads to an additional small correction of the overall dynamics.
In order to give an idea of the magnitude of this effect, we plot the simulation result excluding the direct EEA term (this model curve has no physical meaning). 
The time at which direct and diffusion assisted EEA contribute equally to the exciton decay is given by $t=(\frac{B}{A})^2$. 
Taking the values of $A\approx8\cdot10^{-3}\frac{\rm{nm}^3}{\rm{fs}}$ and $B\approx5\frac{\rm{nm}^3}{\sqrt{\rm{fs}}}$ used for modelling our data, we obtain $t\approx390\,\rm{ps}$, well beyond the delay range measured in the experiment.

\subsection{Derivation of the Rate Equation Model}
\subsubsection{Incoherent Exciton Dynamics in an Organic Crystal}

In the following, we describe the dynamics of excitons by taking into account migration of excitons via F\"orster transfer and exciton-exciton annihilation on the basis of the work published by Jang \textit{et. al} \cite{jang1995} in molecular solutions. 
In the organic crystal the molecules are fixed to their lattice position. 
Therefore we can neglect the first term in Eq.\,2.4 of Ref.\citenum{jang1995}, which accounts for diffusion of the donor molecules in solution. 
Since in our case donor and acceptor molecules are of the same kind, we will distinguish between molecules in an excited state $e$ (hosting an exciton) and molecules in the ground state $g$.
The temporal evolution of the exciton concentration $n_e(\bf{r})$ follows the rate equation

\begin{align}\label{DGL_ce}
\frac{\partial}{\partial t} n_e(\mathbf{r}, t) = & - k_S \; n_e(\mathbf{r}, t) \nonumber \\ 
& - \int d^3r' \; S_{eg}(\mathbf{r}-\mathbf{r'}) \left[ n_{eg}(\mathbf{r},\mathbf{r'}, t) - n_{ge}(\mathbf{r},\mathbf{r'}, t)\right] \nonumber \\
& - \frac{1}{2} \int d^3r' \;  S_{ee}(\mathbf{r}-\mathbf{r'}) n_{ee}(\mathbf{r},\mathbf{r'}, t).
\end{align}
Here $k_S$ denotes the rate constant for radiative decay of an exciton. $ S_{eg}(\mathbf{r}-\mathbf{r'})$ describes the interaction between an exciton at $\mathbf{r}$ and a molecule in the ground state at $\mathbf{r'}$. In F\"orster theory, this interaction is assumed to be of the form

\begin{equation}
S_{eg}(\mathbf{r}-\mathbf{r'})= k_S \; \frac{R_{eg}^6}{|\mathbf{r}-\mathbf{r'}|^6},
\label{Eq:S_eg}
\end{equation}
where $R_{eg}$ describes the critical separation of an excited and a ground state molecule at which the transfer rate of the exciton via dipole-dipole interactions equals it's self-decay rate.
The pair distribution function $n_{eg}$ represents the probability density to find an exciton at $\mathbf{r}$ and a molecule in the ground state at $\mathbf{r'}$, while $n_{ge}$ describes the reverse situation.
Accordingly, all of the distribution functions are time dependent.
The two terms in the second line of Eq.\,\ref{DGL_ce} describe the change of local exciton concentration at $\mathbf{r}$ due to transfer to $\mathbf{r'}$ or from $\mathbf{r'}$.
In an analog manner, the third line of Eq.\,\ref{DGL_ce} corresponds to exciton-exciton annihilation, where n$_{ee}$ is the joint probability density to find one exciton at position $\mathbf{r}$ and another at position $\mathbf{r'}$ at the same time. 
$S_{ee}(\mathbf{r}-\mathbf{r'})$ follows the same form as $S_{eg}(\mathbf{r}-\mathbf{r'})$ (cf. Eq.\,\ref{Eq:S_eg}). 
The factor 1/2 comes in because one of the two excitons survives the annihilation process.
On each lattice site there either is an exciton or not. 
Thus:
\begin{equation}\label{trick1a}
 n_{ee}(\mathbf{r},\mathbf{r'}, t) + n_{eg}(\mathbf{r},\mathbf{r'}, t) = \frac{1}{V_{\mathrm{m}}} \; n_{e}(\mathbf{r}, t),
\end{equation}
\begin{equation}\label{trick1b}
 n_{ee}(\mathbf{r},\mathbf{r'}, t) + n_{ge}(\mathbf{r},\mathbf{r'}, t) = \frac{1}{V_{\mathrm{m}}} \; n_{e}(\mathbf{r'}, t)
\end{equation}
and therefore
\begin{equation}
n_{eg}(\mathbf{r},\mathbf{r'}, t) - n_{ge}(\mathbf{r},\mathbf{r'}, t) = \frac{1}{V_{\mathrm{m}}} \; \left[n_{e}(\mathbf{r}, t) - n_{e}(\mathbf{r'}, t) \right]
\end{equation}
with the volume of a molecule $V_{\mathrm{m}}$. 
Making use of this, we rewrite the second line of Eq.\,\ref{DGL_ce} and get 
\begin{align} \label{DGL_ce_b}
\frac{\partial}{\partial t} n_e(\mathbf{r}, t) = & - k_S \; n_e(\mathbf{r}, t) \nonumber \\ 
& - \frac{1}{V_{\mathrm{m}}} \int d^3r' \; S_{eg}(\mathbf{r}-\mathbf{r'}) \left[ n_{e}(\mathbf{r}, t) - n_{e}(\mathbf{r'}, t)\right] \nonumber \\
& - \frac{1}{2} \int d^3r' \;  S_{ee}(\mathbf{r}-\mathbf{r'}) n_{ee}(\mathbf{r},\mathbf{r'}, t).
\end{align}
The second line describes the migration of excitons by F\"orster transfer and vanishes for a homogeneous distribution of excitons.
\\\\
For the exciton-exciton pair concentration $n_{ee}$ we can write a rate equation in a similar form as  Eq.\,\ref{DGL_ce}:
\begin{align} \label{DGL_cee}
\frac{\partial}{\partial t} n_{ee}(\mathbf{r},\mathbf{r'}, t) = & - 2 k_S \; n_{ee}(\mathbf{r},\mathbf{r'}, t) - S_{ee}(\mathbf{r}-\mathbf{r'}) n_{ee}(\mathbf{r},\mathbf{r'}, t) \nonumber \\ 
& + \int d^3r'' \; \{ S_{eg}(\mathbf{r}-\mathbf{r''}) \left[ n_{gee}(\mathbf{r},\mathbf{r'},\mathbf{r''}, t) - n_{eeg}(\mathbf{r},\mathbf{r'},\mathbf{r''}, t) \right] \nonumber \\
	&\;\;\;\; +  S_{eg}(\mathbf{r'}-\mathbf{r''}) \left[ n_{ege}(\mathbf{r},\mathbf{r'},\mathbf{r''}, t) - n_{eeg}(\mathbf{r},\mathbf{r'},\mathbf{r''}, t)\right] \}  \nonumber \\
& - \frac{1}{2} \int d^3r'' \; \left[ S_{ee}(\mathbf{r}-\mathbf{r''}) +  S_{ee}(\mathbf{r'}-\mathbf{r''})  \right] n_{eee}(\mathbf{r},\mathbf{r'},\mathbf{r''}, t).
\end{align}
Equivalent to Eqs.\,\ref{trick1a} and \ref{trick1b} we can write
\begin{equation}\label{trick2}
n_{eee}(\mathbf{r},\mathbf{r'},\mathbf{r''}, t) + n_{gee}(\mathbf{r},\mathbf{r'},\mathbf{r''}, t) = \frac{1}{V_{\mathrm{m}}} \; n_{ee}(\mathbf{r'},\mathbf{r''}, t)
\end{equation}
\begin{equation}\label{trick2a}
n_{eee}(\mathbf{r},\mathbf{r'},\mathbf{r''}, t) + n_{eeg}(\mathbf{r},\mathbf{r'},\mathbf{r''}, t) = \frac{1}{V_{\mathrm{m}}} \; n_{ee}(\mathbf{r},\mathbf{r'}, t).
\end{equation}
Thereby we obtain the rate equation for the exciton pair concentration
\begin{align}
\frac{\partial}{\partial t} n_{ee}(\mathbf{r},\mathbf{r'}, t) = & - 2 k_S \; n_{ee}(\mathbf{r},\mathbf{r'}, t) - S_{ee}(\mathbf{r}-\mathbf{r'}) n_{ee}(\mathbf{r},\mathbf{r'}, t) \nonumber \\ 
& + \frac{1}{V_{\mathrm{m}}} \int d^3r'' \; \{ S_{eg}(\mathbf{r}-\mathbf{r''}) \left[ n_{ee}(\mathbf{r'},\mathbf{r''}, t) - n_{ee}(\mathbf{r},\mathbf{r'}, t) \right] \nonumber \\
&\;\;\;\;+ S_{eg}(\mathbf{r'}-\mathbf{r''}) \left[ n_{ee}(\mathbf{r},\mathbf{r''}, t) - n_{ee}(\mathbf{r},\mathbf{r'}, t) \right] \} \nonumber \\
& - \frac{1}{2} \int d^3r'' \; \left[ S_{ee}(\mathbf{r}-\mathbf{r''}) +  S_{ee}(\mathbf{r'}-\mathbf{r''})  \right] n_{eee}(\mathbf{r},\mathbf{r'},\mathbf{r''}, t).
\end{align}
Slightly rearranged:
\begin{align}
\frac{\partial}{\partial t} n_{ee}(\mathbf{r},\mathbf{r'}, t) = & - 2 k_S \; n_{ee}(\mathbf{r},\mathbf{r'}, t) - S_{ee}(\mathbf{r}-\mathbf{r'}) n_{ee}(\mathbf{r},\mathbf{r'}, t) \nonumber \\ 
& - \frac{1}{V_{\mathrm{m}}} \int d^3r'' \; \left[S_{eg}(\mathbf{r}-\mathbf{r''}) + S_{eg}(\mathbf{r'}-\mathbf{r''}) \right]\;  n_{ee}(\mathbf{r},\mathbf{r'}, t) \nonumber \\
& + \frac{1}{V_{\mathrm{m}}} \int d^3r'' \left[ S_{eg}(\mathbf{r}-\mathbf{r''}) n_{ee}(\mathbf{r'},\mathbf{r''}, t) + S_{eg}(\mathbf{r'}-\mathbf{r''}) n_{ee}(\mathbf{r},\mathbf{r''}, t) \right] \nonumber \\
& - \frac{1}{2} \int d^3r'' \; \left[ S_{ee}(\mathbf{r}-\mathbf{r''}) +  S_{ee}(\mathbf{r'}-\mathbf{r''})  \right] n_{eee}(\mathbf{r},\mathbf{r'},\mathbf{r''}, t).
\end{align}
On the right hand side, the two terms in the first line correspond to radiative decay of either of the excitons at $\mathbf{r}$ or $\mathbf{r'}$ and exciton-exciton annihilation between $\mathbf{r}$ and $\mathbf{r'}$. 
The second and third line describe exciton diffusion and the last line the decay of the pair concentration due to interaction of either of the two excitons with a third one. 
\\\\
In a next step, we are introducing the non-equilibrium correlation function $\rho (|\mathbf{r}-\mathbf{r'}|, t)$ according to Eq.\,2.7 of Jang {\it et al.} in Ref.\citenum{jang1995}. The two-exciton concentration takes then the form

\begin{equation}\label{trick3a}
n_{ee}(\mathbf{r},\mathbf{r'}, t) = n_e(\mathbf{r}, t) n_e(\mathbf{r'}, t) \rho (|\mathbf{r}-\mathbf{r'}|, t), 
\end{equation}
with its time derivative
\begin{align}\label{S16}
\frac{\partial}{\partial t} n_{ee}(\mathbf{r},\mathbf{r'},t) = &
\left(\frac{\partial n_e(\mathbf{r},t)}{\partial t}  n_e(\mathbf{r'},t) +   n_e(\mathbf{r},t) \frac{\partial n_e(\mathbf{r'},t)}{\partial t} \right) \;\rho (|\mathbf{r}-\mathbf{r'}|,t) \nonumber \\ & +  n_e(\mathbf{r},t)  n_e(\mathbf{r'},t) \frac{\partial \rho(|\mathbf{r}-\mathbf{r'}|,t)}{\partial t}.
\end{align}
In the same way, we approximate the three-exciton concentration by
\begin{align}\label{trick3b}
n_{eee}(\mathbf{r},\mathbf{r'},\mathbf{r''}, t) = n_e(\mathbf{r}, t) n_e(\mathbf{r'}, t)  n_e(\mathbf{r''}, t) \rho (|\mathbf{r}-\mathbf{r'}|, t) \rho (|\mathbf{r}-\mathbf{r''}|, t) \rho (|\mathbf{r'}-\mathbf{r''}|, t).
\end{align}
In the above approximation, Eq.\,\ref{DGL_ce_b} becomes
\begin{align} \label{DGL_ce_c}
\frac{\partial}{\partial t} n_e(\mathbf{r}, t) = & - k_S \; n_e(\mathbf{r}, t) \nonumber \\ 
& - \frac{1}{V_{\mathrm{m}}} \int d^3r' \; S_{eg}(\mathbf{r}-\mathbf{r'}) \left[ n_{e}(\mathbf{r}, t) - n_{e}(\mathbf{r'}, t)\right] \nonumber \\
& - \frac{1}{2} \int d^3r' \;  S_{ee}(\mathbf{r}-\mathbf{r'}) n_{e}(\mathbf{r},t) n_{e}(\mathbf{r'},t) \rho(|\mathbf{r}-\mathbf{r'}|,t).
\end{align}
The integrals cover only distances bigger than the molecular radius $r_m$ to prevent unphysical self-interaction of excitons. 
Equation\,\ref{DGL_ce_c} will be used to formulate the model for exciton dynamics in a molecular layer ontop of a metal substrate.
\\\\
In order to find an approximate solution for the non-equilibrium correlation function, we consider the case of a spatially homogeneous system, which means $n_e(\mathbf{r}, t) = n_e(t)$. Then the second line in Eq.\,\ref{DGL_ce_c} vanishes, since the concentration will not change by migration, but only by annihilation:
\begin{eqnarray}\label{DGL_ce_d}
\frac{\partial}{\partial t} n_e(t) &=& - k_S \; n_e(t)   - \frac{1}{2} n_{e}^2(t) \int d^3r' \;  S_{ee}(\mathbf{r}-\mathbf{r'})  \rho(|\mathbf{r}-\mathbf{r'}|,t) \\
&=&  - k_S \; n_e(t)   - \frac{1}{2} k_Q(t) \;  n_{e}^2(t) 
\end{eqnarray} 
The integral on the right side of Eq.\,\ref{DGL_ce_d} is the rate constant of exciton quenching $k_Q$ for which we are searching an analytic expression \cite{jang1995,fennel2015}.\\\\ 
Furthermore for $n_e(\mathbf{r}, t) = n_e(t)$ Eq.\,\ref{S16} reads:
\begin{align} \label{DGL_cee_d}
\frac{\partial}{\partial t} n_{ee}(\mathbf{r},\mathbf{r'},t) & = 
2\; n_e(t) \;\frac{\partial n_e(t)}{\partial t}\; \rho(|\mathbf{r}-\mathbf{r'}|,t) +   n_e^2(t) \; \frac{\partial \rho(|\mathbf{r}-\mathbf{r'}|,t)}{\partial t} \nonumber \\
& = n_e^2(t) \;\rho(|\mathbf{r}-\mathbf{r'}|,t)\left[-2k_S   -  n_{e}(t) \, \int d^3r'' \,  S_{ee}(\mathbf{r}-\mathbf{r''})  \rho(|\mathbf{r}-\mathbf{r''}|,t)\right] \nonumber \\
& \quad + n_e^2(t) \;\frac{\partial \rho(|\mathbf{r}-\mathbf{r'}|,t)}{\partial t}. 
\end{align}
Inserting Eqs.\,\ref{trick3a} and \ref{trick3b} in Eq.\,\ref{DGL_cee} and combining with Eq.\,\ref{DGL_cee_d}, we get:
\begin{align} \label{DGL_cee_e}
\frac{\partial}{\partial t} \rho(|\mathbf{r}-\mathbf{r'}|,t) = &  
-S_{ee}(\mathbf{r}-\mathbf{r'})  \rho(|\mathbf{r}-\mathbf{r'}|,t)\nonumber \\
& - \frac{2}{V_{\mathrm{m}}}  \rho(|\mathbf{r}-\mathbf{r'}|,t) \int d^3r'' \,  S_{eg}(\mathbf{r}-\mathbf{r''})  \nonumber \\
& + \frac{2}{V_{\mathrm{m}}}   \int d^3r'' \,  S_{eg}(\mathbf{r}-\mathbf{r''})  \rho(|\mathbf{r'}-\mathbf{r''}|,t) \nonumber \\
& + n_e(t) \; \rho(|\mathbf{r}-\mathbf{r'}|,t) \; \int d^3r'' \,  S_{ee}(\mathbf{r}-\mathbf{r''}) [ \rho(|\mathbf{r}-\mathbf{r''}|,t) \nonumber \\
& \qquad \qquad -  \rho(|\mathbf{r}-\mathbf{r''}|,t) \rho(|\mathbf{r'}-\mathbf{r''}|,t)  ].
\end{align}
Hereby we made use of the fact that the integral in the thirg line of Eq.\,\ref{DGL_cee_e} is the same as that with $\mathbf{r}$ and $\mathbf{r'}$ exchanged.\\\\
Since all quantities depend only on distances, we can transform our coordinate system.
\begin{equation} \label{DGL_ce_e}
 \mathbf{r} - \mathbf{r'} = \mathbf{r_1}, \qquad  \mathbf{r} - \mathbf{r''} = \mathbf{r_2}, \qquad\mathbf{r'} - \mathbf{r''} = \mathbf{r_2} - \mathbf{r_1}.
\end{equation}

\begin{align} \label{DGL_cee_f}
\frac{\partial}{\partial t} \rho(r_1,t) = &  
-S_{ee}(r_1)  \rho(r_1,t)\nonumber \\
& - \frac{2}{V_{\mathrm{m}}}  \rho(r_1,t) \int d^3r_2 \,  S_{eg}(r_2)  \nonumber \\
& + \frac{2}{V_{\mathrm{m}}}   \int d^3r_2 \,  S_{eg}(r_2)  \rho(|\mathbf{r}_2-\mathbf{r}_1|,t) \nonumber \\
& + n_e(t) \; \rho(r_1,t) \; \int d^3r_2 \,  S_{ee}(r_2) \left[ \rho(r_2,t) -  \rho(r_2,t) \rho(|\mathbf{r}_2-\mathbf{r}_1|,t)  \right]
\end{align}

and factoring out in the third line
\begin{align} \label{DGL_cee_g}
\frac{\partial}{\partial t} \rho(r_1,t) = &  
-S_{ee}(r_1)  \rho(r_1,t)\nonumber \\
& - \frac{2}{V_{\mathrm{m}}}  \rho(r_1,t) \int d^3r_2 \,  S_{eg}(r_2)  \nonumber \\
& + \frac{2}{V_{\mathrm{m}}}   \int d^3r_2 \,  S_{eg}(r_2)  \rho(|\mathbf{r}_2-\mathbf{r}_1|,t) \nonumber \\
& + n_e(t) \; \rho(r_1,t) \; \int d^3r_2 \,  S_{ee}(r_2)  \rho(r_2,t)\left[1 -   \rho(|\mathbf{r}_2-\mathbf{r}_1|,t)\right].
\end{align}
Since we are exciting only 0.6\,\% of the molecules the exciton density $n_e$ is small compared to $1/V_m$.
Therefore, we can neglect the last term in Eq.\,\ref{DGL_cee_g} compared to the other terms.
For direct comparison to Ref.\citenum{jang1995}, we rewrite the last equation to
\begin{align} \label{DGL_cee_h}
\frac{\partial}{\partial t} \rho(r_1,t) = &  
-S_{ee}(r_1)  \rho(r_1,t)\nonumber \\
& + \frac{2}{V_{\mathrm{m}}}   \int d^3r_2 \,  S_{eg}(r_2)  \left[ \rho(|\mathbf{r}_2-\mathbf{r}_1|,t) - \rho(r_1,t)\right].
\end{align}
Besides the factor of 2,  this equation corresponds to Eq.\,3.6 of Jang \textit{et al.} \cite{jang1995} considering only the decay by annihilation of one of the two excitons and the hopping of one of them to another molecule. 
Approximate solutions can be found for two limiting cases: If exciton migration is slow compared to exciton annihilation (F\"orster limit), the integral can be neglected and we obtain

\begin{align} \label{DGL_rho_a}
\rho_F (r_1,t) = &  \rho(r_1,0)\,\mathrm{e}^{-S_{ee}(r_1) t},
\end{align}
with $\rho(r_1,0) = 1 $, resulting in a rate constant of exciton quenching
\begin{align}\label{DGL_kQ_a}
k_{QF}(t) &=  \int d^3r' \;  S_{ee}(\mathbf{r}-\mathbf{r'})  \rho_F(|\mathbf{r}-\mathbf{r'}|,t) \nonumber\\ & =  \frac{2\pi}{3} \sqrt{\frac{\pi k_S R_{ee}^6}{t}}\; = \; \frac{B}{\sqrt{t}}.  
\end{align}
In the limit of fast exciton migration, the integral can no longer be neglected. According to Jang \textit{et al.} \cite{jang1995}, taking into account the lowest order of a Taylor expansion leads in the steady state limit to 

\begin{align}
k_{QD} &=  \frac{\Gamma(3/4)}{2\,\Gamma(5/4)} \left(\frac{4\pi}{3}\right)^{3/4} \frac{4\pi k_S}{V_m} \sqrt{R_{ee}^{3} R_{eg}^{9}} \\
&=4\pi\cdot 1.411 \sqrt[4]{k_{\rm S} D_{\rm eff}^3 R_{\rm ee}^{6}} \; = \; A
\end{align}
Thereby the prefactor with Euler's Gamma functions has a numerical value of $\approx$0.676. Since $k_{QD}$ describes the migration assisted exciton-exciton annihilation, the term depends on $R_{eg}$ as well as $R_{ee}$. 
Note, that the additional factor 2 in Eq.\,\ref{DGL_cee_h} compared to Ref.\citenum{jang1995} results in an additional factor of $2^{3/4}$ for $k_{QD}$.
An approximate solution for Eq.\,\ref{DGL_ce_d} for all time scales can be given by taking for $k_Q$ the sum of the solutions for the limiting cases 
\begin{align}\label{DGL_kQ_total}
k_{Q}(t) &=  4\pi\cdot 1.411 \sqrt[4]{k_{\rm S} D_{\rm eff}^3 R_{\rm ee}^{6}} +  \frac{2\pi}{3} \sqrt{\frac{\pi k_S R_{ee}^6}{t}} \; = \; A + \frac{B}{\sqrt{t}} , 
\end{align}
resulting in the following differential equation for the exciton density
\begin{eqnarray}\label{DGL_ne_final}
\frac{\partial}{\partial t} n_e(t) = - k_S \; n_e(t)   - \frac{1}{2}\left(A + \frac{B}{\sqrt{t}}\right) n_{e}^2(t) .
\end{eqnarray}
Please remember that this is the solution for a spatially homogeneous system.

\subsubsection{Exciton-Exciton Annihilation in a spatially inhomogeneous system}

\begin{figure*}[t]
    \centering
	\includegraphics[width=\textwidth]{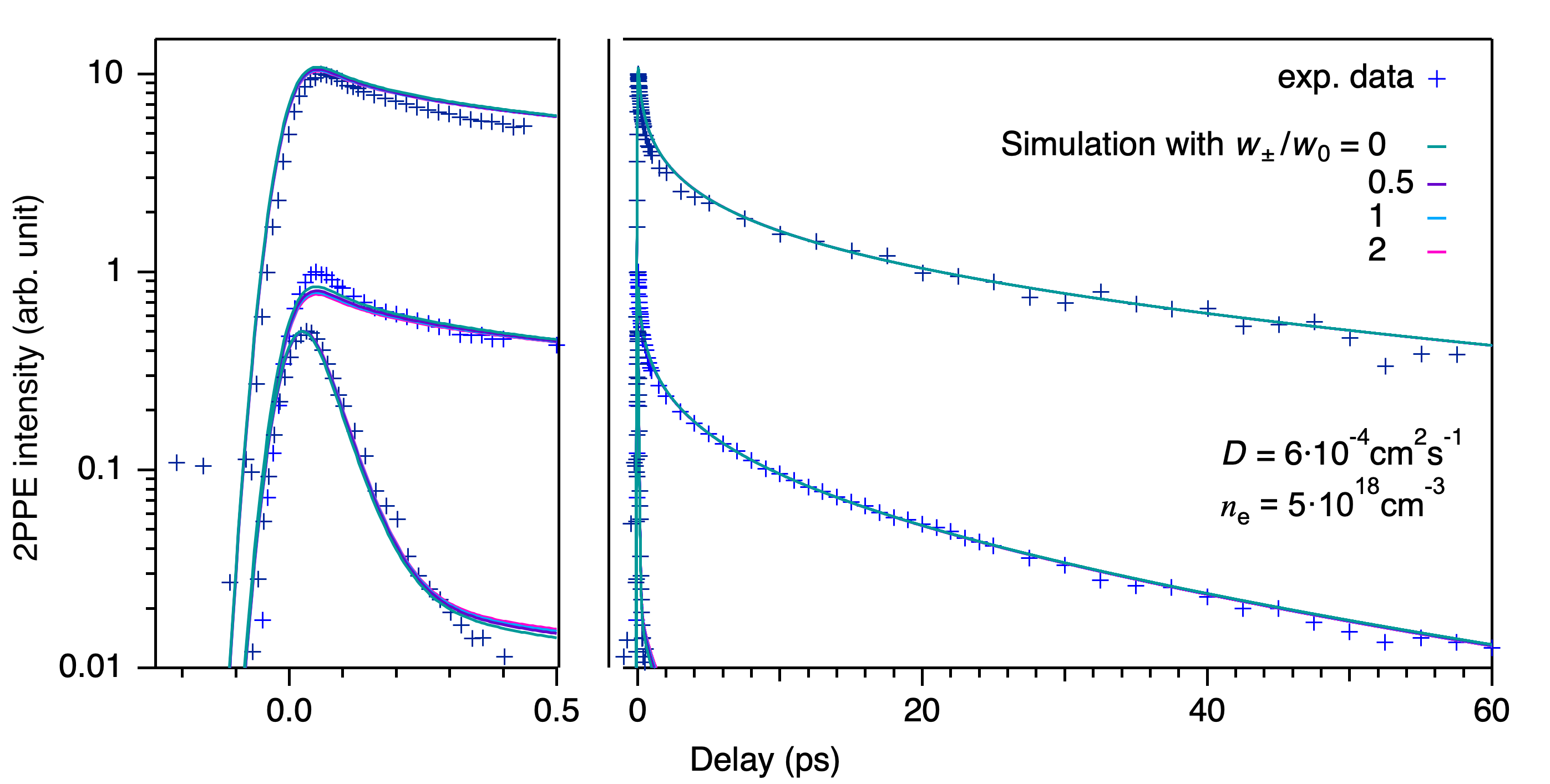}
	\caption{Comparison of experimental data and modelled curves taking into account different weighting factors for the influence of the neighboring layers. }
    \label{fig_weighting}
\end{figure*}

In the previous section, we deduced the rate equation of exciton dynamics for the specific case of a spatially homogeneous system. 
For the case of a thin $\alpha$-6T film on a metal substrate, we can assume the system to be homogeneous parallel to the surface. 
Along the surface normal, however, the interaction with the metal substrate and the interface to vacuum lead to the build up of a strong gradient in the exciton density. 
In order to consider this in our rate equation model, we keep the diffusion term (Eq.\,\ref{DGL_ce_c}, second line). 
Discretizing the molecular film in individual layers $j$, the diffusion term reads as:
\begin{align} 
\left[ \frac{\partial}{\partial t} n_{e}(\mathbf{r}, t)\right]_{\mathrm{mig}} = & - \frac{1}{V_{\mathrm{m}}} \int d^3r' \; S_{eg}(\mathbf{r}-\mathbf{r'}) \left[ n_{e}(\mathbf{r}, t) - n_{e}(\mathbf{r'}, t)\right] \nonumber \\
= & \frac{1}{r_{\mathrm{m}}^2} \sum_j \int d^2r' \;  \frac{k_S R_{eg}^6}{ ((j r_m)^2 + r'^2)^3} \; \left[n_{e}(z,t) - n_{e}(z + j r_m,t)\right]  \\ 
= & \int d^2r' \;  \frac{k_S R_{eg}^6}{(( r_m)^2 + r'^2)^3} \; \left[ \frac{2}{r_{\mathrm{m}}^2} n_{e}(z,t) - n_{e}(z +  r_m,t) - n_{e}(z - r_m,t)\right]    \\ 
= & - \int d^2r' \;  \frac{k_S  R_{eg}^6}{(( r_m)^2 + r'^2)^3} \; \left[ \frac{{\rm d}^2 }{{\rm d}z^2}n_{e}(z)  \right]  \\
= & - D_{\mathrm{eff}} \; \left[ \frac{{\rm d}^2 }{{\rm d}z^2}n_{e}(z)  \right].
\end{align}
Thereby, the 3-dim. integral is separated into an in-plane integral and a sum over the individual layers $j$. 
In the second step, we considered only the nearest neighbor layers in the sum separated by the molecular spacing $r_m$. 
In the third step, we used the expression for the discrete second derivative. 
Comparing to the standard diffusion equation, we get
\begin{align}
D_{\mathrm{eff}} &=  \int d^2r' \;  \frac{k_S R_{eg}^6}{(( r_m)^2 + r'^2)^3} \\
&= -\frac{\pi}{2}\frac{k_S R_{eg}^6}{(r_m^2+r'^2)^2}\bigg |_{0}^{\infty}=\frac{\pi k_S  R_{eg}^6}{2 r_m^4}.
\end{align}
Accordingly, we obtain for the exciton diffusion or migration the following contribution
\begin{align}\label{migration}
\left[ \frac{\partial}{\partial t} n_{e}(\mathbf{r}, t)\right]_{\mathrm{mig}} = & -\frac{D_{\mathrm{eff}}}{r_m^2}\;\left[ 2 n_{e}(z,t) - n_{e}(z +  r_m,t) - n_{e}(z - r_m,t)\right]\\
= & -\frac{\pi k_S  R_{eg}^6}{2 r_m^6}\;\left[ 2 n_{e}(z,t) - n_{e}(z +  r_m,t) - n_{e}(z - r_m,t)\right].
\end{align}
Note that due to the discretization of the layered system along the z-axis, the above result for the effective diffusion constant is a factor $3/2$ larger than in the continuous isotropic theory \cite{jang1995}. 
Since to our knowledge the hopping probability in solid $\alpha$-6T is not reported in literature, we assumed a value of $D_{\mathrm{eff}} = 6*10^{-4}$ cm$^2$/s in our simulations. 
This value translates into a diffusion constant for the isotropic case of $D_{\mathrm{eff}} = 4*10^{-4}$ cm$^2$/s. \\\\
The exciton-exciton annihilation rate (Eq.\,\ref{DGL_ce_c}, third line) can be approximated in the inhomogeneous system in a similar way. 
\begin{align}
\left[ \frac{\partial}{\partial t} n_{e}(\mathbf{r}, t)\right]_{\mathrm{EEA}} = &\; - \frac{1}{2} \int d^3r' \;  S_{ee}(\mathbf{r}-\mathbf{r'}) n_{e}(\mathbf{r},t) n_{e}(\mathbf{r'},t) \rho(|\mathbf{r}-\mathbf{r'}|,t) \\
&\approx \int d^3r' \;  \frac{k_S R_{ee}^6}{(\mathbf{r}-\mathbf{r'})^6}\rho(|\mathbf{r}-\mathbf{r'}|,t) \; n_{e}(z,t) (n_{e}(z,t) + \frac{d n_e(t)}{dz} \Delta z') \\
&= \int d^3r' \;  \frac{k_S R_{ee}^6}{(\mathbf{r}-\mathbf{r'})^6}\rho(|\mathbf{r}-\mathbf{r'}|,t) \; n_{e}(z,t)^2 
\end{align}
If we expand the exciton density in a Taylor series, the linear term will cancel out.
We thereby obtain the same contribution of exciton-exciton annihilation as in the isotropic case, now with the local exciton density in the layer under consideration.
However, in the case of exciton dynamics in thin films, the exciton concentration can vary in a strongly non-linear manner.
Because of the $r^{-6}$ dependence only neighboring layers will contribute significantly to EEA.
Therefore we discretize the adsorbate layer in the same way as for the diffusion term

\begin{align}
(S41) &\approx  \frac{1}{r_m} \sum_j \int d^2r' \;  \frac{k_S R_{ee}^6}{((j r_m)^2 + r'^2)^3}\rho(|\mathbf{r}-\mathbf{r'}|,t) \; N_{e}(z,t) N_{e}(z + j r_m,t)  \\
&=   \frac{1}{r_m} \sum_j 2 \pi  \int r' dr' \;  \frac{k_S R_{ee}^6}{ \;((j r_m)^2 + r'^2)^3}\rho( \sqrt{(j r_m)^2 + r'^2},t) \; N_{e}(z,t) N_{e}(z + j r_m,t).
\end{align}
Here, $N_e(z,t) = n_e(z,t)\cdot r_m$ denote exciton densities per area per layer. 
According to Eq.\,\ref{trick3a}, the non-equilibrium correlation function $\rho$ does not depend on the exciton density. Therefore we assume the same $\rho(|\mathbf{r}-\mathbf{r'}|,t)$ to be applicable as in the isotropic model.
This means that for a homogeneous exciton density, we have to obtain the same annihilation rate in the layered model as in the continuous one. 
The contributions to EEA from the layer under consideration and from adjacent layers are expected to depend strongly on the actual layer structure. 
As an approximation, we write the exciton-exciton annihilation rate following Eq.\,\ref{DGL_ne_final} as
\begin{equation}
\left[\frac{{\rm d}N}{{\rm d}t}\right]_{\mathrm{EEA}} = - \frac{1}{2  r_m}\left(A + \frac{B}{\sqrt{t}}\right) N_{e}(z,t)\cdot \left[w_0 N_{e}(z,t) +\; w_{\pm} N_{e}(z-r_m,t) + w_{\pm} N_{e}(z+r_m,t),     \right]   
\end{equation}
with the normalization $w_0 + 2w_{\pm} = 1$.  
To estimate the influence of contributions from the different layers on the overall exciton dynamics, we run our simulation with $r_m = d $ and $w_{\pm}/w_0 = $0, 0.5, 1 and 2. 
As already noted EEA is essential to describe the exciton population dynamics at early times. 
However, as can be seen from Fig.\,\ref{fig_weighting} left panel, the result of the simulation does not critically depend on the weighting factors in the exciton-exciton annihilation rate. 

\clearpage
\bibliography{6T-DRS_2PPE,excdynbib}